\documentclass[11pt]{article}
\usepackage[a4paper,margin=29mm]{geometry}
\usepackage[T1]{fontenc}
\usepackage{lmodern}
\usepackage{amsmath,amssymb,amsthm,mathtools}
\usepackage{booktabs,microtype,tikz,float}
\usepackage{array}
\usepackage[hidelinks]{hyperref}
\ifdefined\pdfinfoomitdate \pdfinfoomitdate=1 \pdftrailerid{} \fi
\hypersetup{
 pdftitle={Online two-tape simulation of multitape Turing machines in Theta(T log T / log log T) time},
 pdfauthor={Obinna Okechukwu},
 pdfsubject={Online simulation of multitape Turing machines and deterministic time hierarchies},
 pdfkeywords={Turing machine, tape reduction, online simulation, time hierarchy}}
\newtheorem{theorem}{Theorem}[section]
\newtheorem{proposition}[theorem]{Proposition}
\newtheorem{lemma}[theorem]{Lemma}

\newcommand{\DT}{\mathsf{DTIME}}
\newcommand{\ddoi}[1]{\href{https://doi.org/#1}{\nolinkurl{doi:#1}}}
\newcommand{\R}{\mathbb R}
\newcommand{\Z}{\mathbb Z}
\newcommand{\norm}[1]{\lVert#1\rVert}
\newcommand{\bits}{\operatorname{bits}}
\title{Online two-tape simulation of multitape Turing machines
       in $\Theta(T\log T/\log\log T)$ time}
\author{Obinna Okechukwu}
\date{}

\begin{document}
\maketitle

\begin{abstract}
For online simulation of a $k$-tape Turing machine on $p$ tapes, we prove
that the optimal time for $T$ rounds is $\Theta(T\log T/\log\log T)$
whenever $k>p\ge2$ are fixed and the source alphabet has at least two symbols.
This improves the $O(T\log T)$ upper bound of Hennie and Stearns
(1966) and the $\Omega(T(\log T)^{1/(p+1)})$ lower bound of Paul
for $p+1$ tapes on $p$. Aanderaa had earlier ruled out real-time
reduction by one tape.
The upper bound is attained with two tapes, using linear space
and with no knowledge of the horizon. The simulator predicts head
displacements across blocks and charges failed predictions to
orthogonal components of the motion. For the lower bound, balanced
changes in pop rates make the positions in $p+1$ binary pushdown
stores uncertain at every scale. The lower bound holds even if
on every fixed input each reply tuple need only be correct with
probability $1/2+\gamma$ for a fixed $\gamma>0$. For the union of
deterministic time classes over all finite tape counts, the upper
bound gives $\DT(f)\subsetneq\DT(g)$ for arbitrary $f(n)\ge n$ and
time-constructible $g$ with $f\log f/\log\log f=o(g)$.
The upper and lower bounds and the deterministic time hierarchy
are formally verified in Lean.
\end{abstract}



\section{Introduction}\label{sec:intro}

A Turing machine with several tapes can keep its heads at different
places in a computation. If we use fewer tapes to simulate it,
those logical head positions must be represented by fewer physical
heads. How much time does this reduction cost?
Write $k$ for the source tape count and $p$ for the simulator tape count.
We call the source heads and tapes virtual, and the simulator heads and
tapes physical.
We ask this question with an online requirement: at each round the
simulator reports the tuple of symbols scanned by the virtual heads, receives
the writes and unit moves for that round, and performs them before
the next report. The source may choose its commands using earlier
reports, but the simulator cannot consult future commands or use
the source as workspace. For example, when we simulate three tapes
on two, we cannot simply station one physical head at each of the three
independently moving logical heads. The tapes are one-dimensional,
with one head each. We measure the cumulative number of physical
steps used through the first $T$ rounds.

Hennie and Stearns~\cite[Theorem~1]{HS} showed in 1966 that any fixed
number of tapes can be simulated on two tapes in $O(T\log T)$ time.
Aanderaa~\cite{Aanderaa} ruled out real-time simulation when the number
of tapes is reduced by one. Using an information-theoretic counting
argument~\cite{PSS}, Paul~\cite{Paul} obtained the cumulative lower
bound $\Omega(T(\log T)^{1/(p+1)})$ for $p+1$ tapes on $p$.
Paturi, Seiferas, Simon and Newman-Wolfe~\cite[p.~89]{PSSN} suggested
that the gap might be explained by the failure of the upper bound
to exploit additional target tapes. They state Paul's result for
binary pushdown stores (stacks of bits) and extend it to probabilistic
simulation with correctness on every coin sequence~\cite[Theorems~1 and~4]{PSSN};
see also Paturi and Simon~\cite{PS}. As recently as 2021, Komargodski
and Shi~\cite[p.~68:3]{KS} noted that sublogarithmic overhead was not
known even for a reduction by one tape; their differentially
oblivious simulation uses $\max\{2,k\}$ tapes for a $k$-tape machine
\cite[Theorem~11]{KS}.

We close the gap for every fixed $k>p\ge2$. Two tapes suffice for the
improved upper bound, and a fixed larger number of target tapes
cannot improve its order unless it is at least the source tape count.
The lower bound also allows errors in individual reply tuples.

With logarithms to base two, write
\begin{equation}\label{eq:F}
 F(t)=\frac{t\log(t+2)}{\log\log(t+4)}\qquad(t\ge1).
\end{equation}

\begin{theorem}[Online tape reduction]\label{thm:main}
For every fixed $k\ge1$ and finite source alphabet $\Gamma$ there is
a deterministic two-tape simulator $U$ which, for every source and
every $T\ge1$, performs the first $T$ rounds in at most
$C_{k,\Gamma}F(T)$ physical steps and visits $O_{k,\Gamma}(T)$ physical
cells. It does not receive $T$.

Fix $k>p\ge2$ and $|\Gamma|\ge2$. For each correct online simulator
$M$ on $p$ tapes there are constants $c_M>0$ and $T_M$ such that,
for every $T\ge T_M$, some fixed command stream of length $T$ on
initially blank virtual tapes costs at least $c_M F(T)$ steps.
For randomized $M$, the cost is the expectation over its private
coins. The same conclusion holds if, on every fixed stream, each
entire report is correct with probability at least $1/2+\gamma$,
for a fixed $0<\gamma\le1/2$; the constants may depend on $\gamma$.
\end{theorem}

The denominator $\log\log T$ comes from the subdivision of the $T$
rounds into blocks. Repeatedly halving the blocks produces about
$\log T$ subdivision levels. Both arguments instead group
$\Theta(\log\log T)$ of these levels at a time: over a constant fraction
of the halving levels, a block is divided into
$(\log T)^{\Theta(1)}$ smaller blocks. The resulting number of levels
is $\Theta(\log T/\log\log T)$. The upper construction will use $O(T)$ work
per level for scans, and control separately the total extra work when
a prediction of head motion fails. The lower bound forces $\Omega(T)$ work
per level on average across these levels.

\paragraph{The upper bound.}
Imagine dividing a block of $L$ rounds into $b$ equally long children,
and repeating this subdivision inside each child.
At entry we need only a bounded interval around each virtual head;
call its contents and head position the record for that block.
The saving comes from reusing the part of a record that consecutive
children will both need.
A direct simulation can visit the full record of each virtual tape
once for each child. We save these traversals by first serving just
one child and measuring each virtual head's displacement.

If a head moves by roughly
the same amount in each successive child, the records needed to serve
those children can be kept in a small moving window. Each window
shift retains the overlap and reads only a new strip from the record.
The departing strip is set aside for later writeback.
All the incoming strips lie in one interval, so we can prepare them
with a single scan of the full record and then serve the later
children locally.

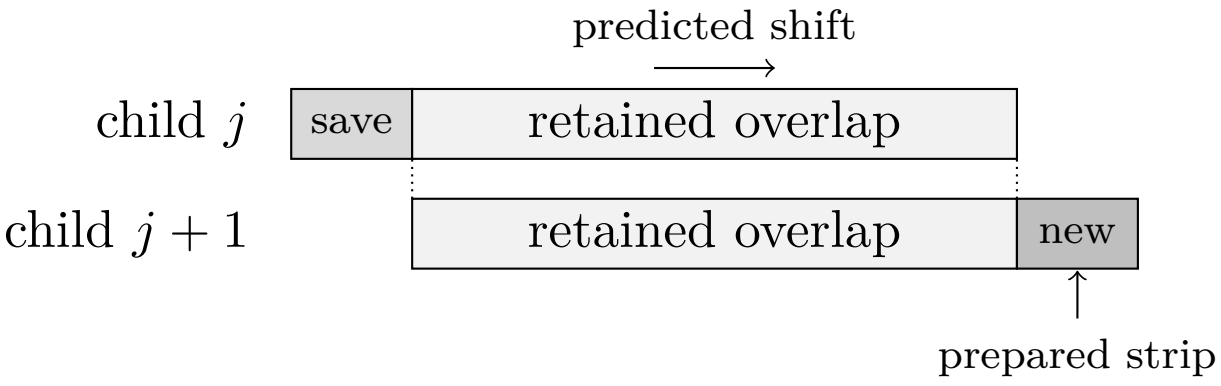
\begin{center}
\begin{tikzpicture}[x=.80cm,y=.66cm,font=\small]
  \node[anchor=east] at (-.18,1.35) {child $j$};
  \node[anchor=east] at (-.18,.25) {child $j+1$};
  \draw[fill=black!15] (0,1) rectangle (1,1.7);
  \draw[fill=black!5] (1,1) rectangle (6,1.7);
  \draw[fill=black!5] (1,-.10) rectangle (6,.60);
  \draw[fill=black!25] (6,-.10) rectangle (7,.60);
  \node at (.5,1.35) {\scriptsize save};
  \node at (3.5,1.35) {retained overlap};
  \node at (3.5,.25) {retained overlap};
  \node at (6.5,.25) {\scriptsize new};
  \draw[densely dotted] (1,.60)--(1,1);
  \draw[densely dotted] (6,.60)--(6,1);
  \draw[->] (3,1.91)--(4,1.91) node[midway,above] {\scriptsize predicted shift};
  \draw[<-] (6.5,-.12)--(6.5,-.60) node[below] {\scriptsize prepared strip};
\end{tikzpicture}\\[-.15em]
{\small Consecutive predicted windows on one virtual tape.}
\end{center}

When the prediction fails, we restore the updated
record and serve the remaining children directly. Thus the simulation
is correct even on a sequence of motions for which the prediction is
poor.

The crucial question is how often the expensive return to the full
record is necessary. A failed prediction implies that the
displacements of the children differ substantially. The squared
variation of their average motions telescopes over a tree of blocks:
the total variation charge over all the scales of a run is at most
the sum of the squares of its individual moves. This is the estimate
that allows the branching factor to grow with the block length.
The physical head paths depend on the motions. The restriction to
oblivious paths, fixed independently of the computation, would
prevent this saving: Pippenger and
Fischer~\cite[p.~378, following Theorem~3]{PF} give a stack transducer
that requires $\Omega(T\log T)$ time for an oblivious simulation.

\paragraph{The lower bound.}
Give $p+1$ virtual pushdown stores independent strings of random bits.
We shall vary the rates at which the bits are read. Within a block,
a speedup in the first half is cancelled by a slowdown in the second:
all choices read the same total number of bits by the end, but their
positions differ at the middle. We make such choices independently for
the stores and recursively across blocks. This keeps the requested
positions uncertain at many scales on the same input.

Fix a child in the middle half of a parent with $b$ children.
If the child takes at most $h$ steps and the parent at most $bh$,
each physical head starts the child within $bh$ cells of its
parent-entry position. Divide that range into intervals of length
$h$. There are $O(b)$ starting intervals per tape, and during the
child a head can visit only its starting interval and its neighbors.
Fix the strings, coins and choices outside the parent. Its tape
contents at entry are fixed, since no command of the parent has
yet been read. There are thus $O(b^p)$ descriptions of the intervals
at parent entry. If few cells are shared with earlier children, a
small patch of their contents at child entry, plus short advice
(the commands, entry state and head offsets), lets us reconstruct
the child's answers.

By contrast, the $p+1$ independent logical read positions have
about $b^{p+1}$ possible choices, if we momentarily suppress the
quantitative losses needed for the proof.

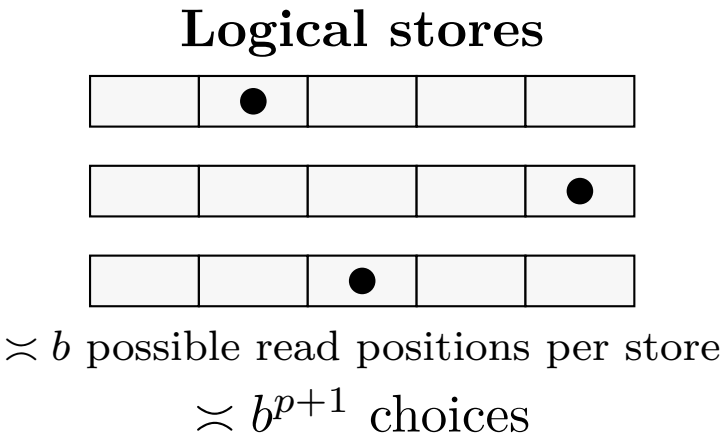
\begin{center}
\begin{tikzpicture}[x=.72cm,y=.54cm,font=\small]
  \node[font=\bfseries\small] at (2.5,4.55) {Logical stores};
  \node[font=\bfseries\small] at (10.1,4.55) {Physical tapes};
  \foreach \y/\c in {3.4/1,2.3/4,1.2/2} {
    \foreach \x in {0,...,4} {
      \draw[fill=black!3] (\x,\y) rectangle +(1,.62);
    }
    \fill (\c+.5,\y+.31) circle (2.5pt);
  }
  \foreach \y/\c in {3.4/1,2.3/3} {
    \foreach \x in {0,...,4} {
      \draw[fill=black!3] (7.6+\x,\y) rectangle +(1,.62);
    }
    \fill[black!25] (7.6+\c,\y) rectangle +(1,.62);
    \draw (7.6+\c,\y) rectangle +(1,.62);
    \fill (7.6+\c+.55,\y+.31) circle (2.5pt);
  }
  \node[font=\scriptsize] at (2.5,.67) {$\asymp b$ possible read positions per store};
  \node[font=\scriptsize] at (10.1,1.77) {$O(b)$ intervals per tape};
  \node at (2.5,-.07) {$\asymp b^{p+1}$ choices};
  \node at (10.1,-.07) {$O(b^p)$ placements};
\end{tikzpicture}\\[-.15em]
{\small For $p=2$: logical read choices and physical starting intervals when the child
and parent satisfy the time bounds. No encoding is prescribed.}
\end{center}

A counting argument on the independent random strings
shows that each physical description with its small patch and
advice can reproduce accurate answers for only a few choices
of each logical position. Most choices therefore require more
time or more revisits to obtain accurate answers. Assigning each
pair of consecutive visits to the smallest block containing both
visits counts these revisits only once across the whole tree.

\paragraph{The common scale.}
For the upper bound the successful scans cost $O(T)$ per level.
At a failed node the extra cost is at most $bL$ up to a constant;
the variation estimate bounds the sum of these costs by
$O(kTb^4)$ when $b$ is the largest branching factor. Taking $b$ to be
at most a small power of $\log T$ keeps that sum within the cost of
the levels. For the lower bound we must allow a cutoff $D$ for fast
computations and the corresponding losses in the description count.
The fraction of logical choices permitting fast, accurate reconstruction
with a small patch is $O(D^{2(p+1)}/b)$, apart from an exceptional set
of strings. Taking $D$ of order $\log T$ and
$b=D^{2p+4}$ makes this fraction small while controlling the cost of
time exceptions.

The online model and its relation to storage commands are specified
in Section~\ref{sec:model}. Section~\ref{sec:windows} gives the logical
window procedure and states the cost that it must achieve.
Section~\ref{sec:energy} derives the bound from that cost, and
Section~\ref{sec:physical} supplies its implementation with two
physical heads. Section~\ref{sec:epochs} makes the simulation work
for every prefix without knowing its length. The lower bound is in
Section~\ref{sec:lower}: the read schedule, the counting argument and
the charge for physical visits are developed in that order.
Both estimates concern cumulative online work.

For deterministic time classes allowing any fixed number of tapes,
the upper bound reduces the overhead in the direct diagonalization
argument from $\log f$ to $\log f/\log\log f$ for arbitrary $f(n)\ge n$.
Section~\ref{sec:hierarchy} proves this consequence and compares it
with the separations for regular bounds already available by padding.
F\"urer~\cite[p.~8]{Furer} obtains a tight hierarchy when both
classes have the same fixed tape count. For tape-number problems
for languages, see Hemmerling~\cite[pp.~1--2]{Hemmerling}; for
diagonalization with designated input and work tapes, see
Salamon and Wehar~\cite[\S\S1.1--1.2]{SW}.

\paragraph{Formal verification.}
The online upper and lower bounds in Theorem~\ref{thm:main}, including
the randomized lower bound, and the deterministic time hierarchy
in Section~\ref{sec:hierarchy} have been formally verified in
Lean~4~\cite{Lean4,TwoTapesLean}. The upper bound is formalized
for an explicit finite-controller two-tape machine with measured
physical steps and space, and the lower bound includes probabilistic
guarantees for individual reports and for the entire sequence of reports.
The pinned proof sources and their machine-checked statements
are publicly available in~\cite{TwoTapesLean}.

\section{Tape rounds and storage commands}\label{sec:model}

We use the tape model of~\cite[pp.~534--535]{HS}. A tape is indexed
by $\Z$. A transition reads and replaces the scanned symbols and moves
each head by $-1$, $0$, or $1$. Several tracks on a physical tape mean a
finite product alphabet, not separately movable heads. The source
alphabet $\Gamma$ contains a blank. All heads start at the origin;
for the upper bound, finite input may already occupy the first tape.
The other tapes are blank. In each round, after receiving the tuple
of $k$ scanned symbols, the source supplies a replacement and move for
each head. The writes precede the moves. The source may use all reports
so far. Only simulator steps are charged; the interface supplies no
workspace. Substituting the transition function of a fixed machine for
the source puts its state in the simulator's finite control. Its input
then starts on one of the two physical tapes, without an extra input head.

In this convention the report specifies the symbols scanned before
the move. For the lower bound it is convenient instead to report
the symbols scanned after carrying out the supplied command.
For example, suppose a head scans $0$ and the cell to its right
contains $1$. After the pre-move report $0$, let the command write
$0$ and move right. The next pre-move report is $1$; in the other
convention that same $1$ is the reply to the command just performed.
For several heads the report is the corresponding tuple. The
two conventions differ by one report, and the following lemma
will let us pass from one to the other.

Paul's staged transducer~\cite[p.~1]{Paul} instead reads one input
symbol, computes and emits its answer before consulting the next input.
The input is one-way and read-only; the output is write-only. The
storage units in~\cite[pp.~89--90]{PSSN} accept a parallel tuple of
commands; a tape unit reports the symbol at its \emph{new} position.
Time includes initialization and is measured through the requested
answer. Reserve the consultation of a command for a transition strictly
after the preceding reply. A model allowing a reply and advance in
one transition can place the advance and consultation after the reply
at constant cost; no part of the next command determines that reply.
We measure randomized correctness on fixed command streams (words), with
no independence requirement between errors at different stages.

\begin{lemma}[Timing of reports]\label{lem:ports}
A staged command transducer and a storage procedure with post-move
replies simulate one another on the same number of work tapes with
constant overhead per transition and $O(1)$ extra steps per stage.
The pre-move reporting convention changes the correspondence by at
most one initial or final report.
\end{lemma}
\begin{proof}
Latch the current command in the finite control until its reply is
printed; only then advance the input. Conversely, hold the client's
command in the controller while the transducer runs, then return its
output. Neither implementation retains a history of input symbols.
For physical tapes with post-move replies, cache the currently scanned
symbols in the finite control. They supply the reads for the next
transition. A usual tape obtains post-move symbols by a stationary
read after a move, rewriting the same symbols.

For a virtual tape starting blank, the initial pre-move report is
known. After action $j$, pause the pre-move procedure at report $j+1$:
this is precisely the post-move reply to action $j$. Conversely,
retain the last post-move reply for the next pre-move report.
For nonblank initial data use the initial scanned tuple for the first
report. These are pathwise correspondences: for a fixed sequence of
actions each translated tuple uses one designated report, not an
intersection of several success events.
\end{proof}

For the lower bound we use a product of $\kappa=p+1$ binary
pushdown stores, initially empty. An input consists of one command for
each store; an output is the tuple of the following bits.
\begin{center}
\begin{tabular}{@{}lll@{}}
\toprule Command & Effect & Reply\\
\midrule
Push $a$ & Place $a\in\{0,1\}$ on top & $a$\\
Test & No change & $1$ if nonempty, else $0$\\
Pop & Remove the top bit if present & Removed bit, else $0$\\
\bottomrule
\end{tabular}
\end{center}
One ordinary tape per store gives a bounded number of steps per command:
mark the bottom, keep the head at the top, and never read abandoned
cells above it. A fixed binary work alphabet can encode the bottom
and the two data values in constant-width blocks. Thus
Theorem~\ref{thm:main}'s upper bound also applies to this product.
Nondeterministic language acceptance has a different tape-reduction
theory: two storage tapes suffice without asymptotic time overhead
in the model of Book, Greibach and Wegbreit~\cite{BGW}.

\section{The part of a tape that must move}\label{sec:windows}

Consider a block of $L$ rounds with known length. If we divide it into
$b$ children and copy a new record from the full parent record before
every child, each transfer can require a whole parent traversal. We
will make a single preparation and carry only a small record forward
whenever successive children move similarly. A call for
the block receives, for each virtual tape, the record of cells
$[-2L,2L]$ in coordinates relative to its entering head. It returns
the same coordinate interval, with all writes incorporated and the
exit position marked. On entry the mark is at the center; on return
the interval is \emph{not} recentered. This convention lets a caller
replace a returned record in its original location. At length one,
five cells per tape suffice to read the scanned symbols, carry out
the command and leave the new marks.

Suppose $L=bm$ with $b\ge2$, and divide the block into $b$ successive
children of length $m$. There is always a direct way of serving a
child: copy the interval of radius $2m$ about its actual entry on
each tape, run the child and put its records back. Before a child
starts, at most $L-m$ rounds have elapsed. Its input interval
therefore lies inside the parent's, since $L-m+2m\le2L$. Doing this
separately for every child can require a traversal of the parent
record for each one.

Run the first child directly and denote its vector of displacements
by $q\in\Z^k$. On tape $i$ the predicted entry of child $j$, for
$j\ge2$, is $c_{j,i}=(j-1)q_i$. Use the closed integer interval
\[
 W_{j,i}=[c_{j,i}-3m,c_{j,i}+3m].
\]
It is the extra $m$ cells on either side that allow the child to
receive its entire radius-$2m$ record from a slightly miscentered
window. All proposed windows are inside the parent:
\[
 |c_{j,i}|+3m\le (b-1)m+3m=L+2m\le 2L .
\]

For a fixed tape put $a_i=|q_i|$ and take $\sigma_i=1$ if $q_i\ge0$,
$\sigma_i=-1$ otherwise. Read the window in direction $\sigma_i$.
Advancing it by $q_i$ removes its first $a_i$ cells and requires the
following cells at the other end:
\begin{equation}\label{eq:fresh}
 c_{j,i}+\sigma_i(3m+1),\ \ldots,\
 c_{j,i}+\sigma_i(3m+a_i) \qquad (2\le j<b).
\end{equation}
For $a_i=0$ this list is empty. Otherwise these lists concatenate
in order into one interval extending beyond $W_{2,i}$. Prepare
them and $W_{2,i}$ from the parent record \emph{after} the first
child has returned. No commands of the remaining children are needed
to determine what to copy.

Let $y_j$ denote the vector of actual positions after child $j$,
still relative to the parent entry. Run child $j$ on the records
centered at its marked entries in the current windows, and copy the
returned records back into the windows. If $j=b$, stop shifting.
If $j<b$, perform a single test for all tapes:
\begin{equation}\label{eq:test}
                \norm{y_j-jq}_\infty\le m .
\end{equation}
On a pass, emit the first $a_i$ \emph{updated} symbols of each
oriented window, keep the overlap and append the corresponding list
\eqref{eq:fresh}. On a failure, stop without shifting any window.
In either case where shifting stops, put all the emitted symbols,
followed by the current whole window, back into the parent record in
their original positions. Finish any unserved children directly.

\begin{figure}[H]
 \centering
 \begin{tikzpicture}[x=.49cm,y=.56cm, font=\small]
   \draw[->] (-5,0) -- (11.4,0) node[right] {$x$};
   \foreach \x in {-4,-2,0,2,4,6,8,10} {
     \draw (\x,.12) -- (\x,-.12) node[below] {\scriptsize $\x$}; }
   \node[left] at (-5,2.35) {$W_2$};
   \node[left] at (-5,1.03) {$W_3$};
   \draw[fill=black!15] (-4.5,1.98) rectangle (-2.5,2.72);
   \draw (-2.5,1.98) rectangle (8.5,2.72);
   \draw (-2.5,.66) rectangle (8.5,1.4);
   \draw[fill=black!15] (8.5,.66) rectangle (10.5,1.4);
   \node at (-3.5,2.35) {\scriptsize out};
   \node at (9.5,1.03) {\scriptsize in};
   \node at (3,2.35) {\scriptsize retained};
   \draw[densely dotted] (-2.5,1.42) -- (-2.5,1.97);
   \draw[densely dotted] (8.5,1.42) -- (8.5,1.97);
   \fill (1,1.03) circle (2pt);
   \draw (4,1.03) circle (2pt);
   \draw (6,1.03) node {$\times$};
 \end{tikzpicture}
 \caption{An attempted shift by two cells after child 3. The old
 center $4$ (open circle) would move to $6$ (cross), but the actual
 head is at $1$ (solid dot). The shaded cells at left were emitted
 after child 2; those at right entered then.}
 \label{fig:shift}
\end{figure}
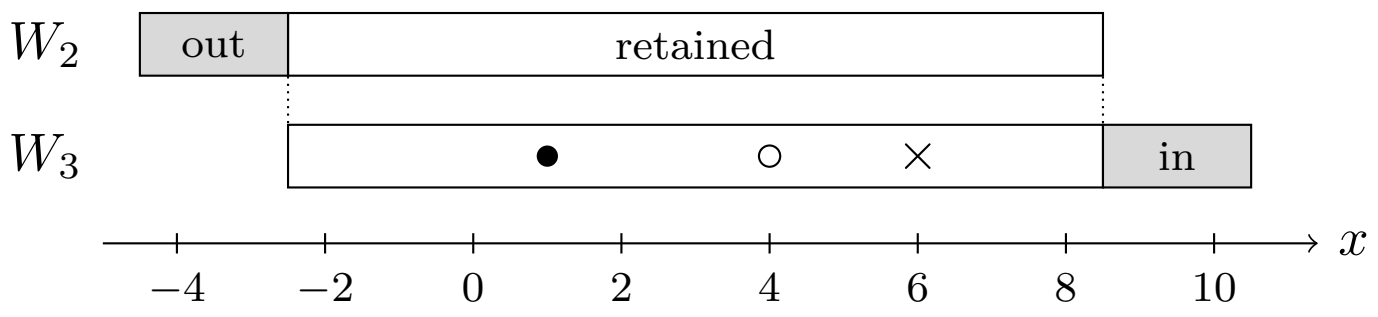

For example, take $b=4$, $m=2$ and one head with successive
displacements $(2,1,-2,0)$. After child 2 its position is $3$;
the proposed center $4$ is within tolerance. The window $[-4,8]$
therefore emits cells $-4,-3$ and becomes $[-2,10]$.
Figure~\ref{fig:shift} shows the next test. Child 3 ends at $1$,
five cells from the proposed center $6$. Restoration uses the
emitted pair followed by $[-2,10]$; only child 4 is left to serve.

\begin{lemma}[Contents of a moving window]\label{lem:window}
The block procedure returns the prescribed records and issues each
round once, in chronological order, for any choices of the virtual
source.
\end{lemma}
\begin{proof}
Induct on the block length. The unit case was described above.
After the first child the initial windows and prepared lists are
copies of the updated tapes. On each tape maintain the following
three statements: the emitted part is final until shifting ends;
the window contains the current symbols and mark; and cells not
yet reached in the forward direction still agree with their
post-first-child values. Cells behind the initial window are not
touched during shifting.

For child 2 the predicted and actual entries coincide. For every
later child served from a window, \eqref{eq:test} at the preceding
boundary puts the actual entry within $m$ of the current center.
Its entire radius-$2m$ record fits. The induction hypothesis gives
the correct reports, writes and exit mark for this child; in
particular its own first report determines the same source command
as on the original tapes. After replacing the records, take the
outgoing symbols from the updated window. If it shifts, the new
lists come from strictly beyond every window used so far, while
the emitted cells are behind every succeeding window. The actual
exit mark is in the new window by \eqref{eq:test}. When $a_i=0$
the window simply retains its updated record.

On a failure the actual exit is at most $2m$ from the old center:
its entry was within $m$ and a child has only $m$ moves. Its mark
is therefore still in the unshifted window. At the last child the
same bound holds without a test. The emitted strips and the final
window cover their union without overlap; write them back in order,
replacing the old mark by the actual exit mark. All other positions
already agree. The direct suffix can now revisit those cells with
their current values. No step of the prefix was repeated.
\end{proof}

The logical procedure tells us which records must be updated. To
turn this into a bound on the running time, we need to realize
the data transfers on two ordinary tapes at a cost that can be
summed over the recursion tree. Denote the physical tapes by $A$ and $B$:
a call receives a
scratch interval on $A$ and its records and working fields on $B$.
For the dyadic branching rule specified in Section~\ref{sec:summing},
we will prove the following bound in Section~\ref{sec:physical}.
First we use it to analyze the running time.

\begin{lemma}[Cost on the two tapes]\label{lem:physical}
There are constants $K,C_1$ depending only on $k,\Gamma$ such that
a nonunit call uses at most
\begin{equation}\label{eq:nodecost}
              C_1 L+C_1 bL\,\mathbf1_{\{\text{a prediction fails in the call}\}}
\end{equation}
transitions outside its children. Each child is invoked once.
The call returns both physical heads to their entering positions,
uses only its $KL$-cell scratch interval on $A$, and the total
length it uses on $B$ is $O_{k,\Gamma}(L)$.
\end{lemma}

\section{The cost of the failed predictions}\label{sec:energy}

Suppose a block of $N=2^S$ rounds has finished. Its first-child
predictions may have succeeded at one scale and failed at another.
A change in the mean motion \emph{between} the children of a block
can be isolated from fluctuations \emph{within} any one of them.
This is what prevents a reversal from being charged at full cost at
several scales. All quantities in this section are formed from the
completed run for purposes of analysis.

Write $v_t\in\{-1,0,1\}^k$ for the vector of moves in round $t$.
For a node $I$ of length $L=bm$ partitioned into $b$ children
of length $m$, write
$d_j=\sum_{t\in I_j}v_t$ for the displacement of its $j$th child
$I_j$, and $\bar d=b^{-1}\sum_{j=1}^b d_j$.
For a block $J$ let $Q(J)=\norm{\sum_{t\in J}v_t}_2^2/|J|$:
the squared average displacement per round, multiplied by the
length of the block. When a parent is split into its children,
the increase in the sum of $Q$ is precisely their variation
in average motion. Define this variation by
\begin{equation}\label{eq:variance}
 E_I=\frac1m\sum_{j=1}^b\norm{d_j-\bar d}_2^2.
\end{equation}
This is the squared length of the component of the motion that is
constant on each child and has zero sum on $I$: its value in child
$j$ is $(d_j-\bar d)/m$. Components for disjoint nodes have
disjoint supports. For nested nodes the one for the ancestor is
constant throughout the descendant, where the latter component has
sum zero.

\begin{lemma}[Sum of the variations]\label{lem:energy}
For the internal nodes of the partition into single rounds,
\begin{equation}\label{eq:energy}
 \sum_I E_I
 =\sum_{t=1}^N\norm{v_t}_2^2-
        \frac1N\left\lVert\sum_{t=1}^N v_t\right\rVert_2^2
 \le kN .
\end{equation}
\end{lemma}
\begin{proof}
Expanding the squares in \eqref{eq:variance} gives
\[
 E_I=\frac1m\sum_{j=1}^b\norm{d_j}_2^2
           -\frac1{bm}\left\lVert\sum_{j=1}^b d_j\right\rVert_2^2
     =\sum_{j=1}^b Q(I_j)-Q(I).
\]
Every nonroot internal term occurs with opposite signs at two
consecutive levels. The surviving child terms are the single rounds,
and each $\norm{v_t}_2^2$ is at most $k$.
\end{proof}

\begin{figure}[H]
\centering
\begin{tikzpicture}[x=1cm,y=.7cm,font=\small]
 \node[anchor=east] at (-.15,1.45) {block contrast};
 \node[anchor=east] at (-.15,.37) {child contrast};
 \draw (0,1.1) rectangle (8,1.8);
 \foreach \x in {2,4,6} {\draw (\x,1.1)--(\x,1.8);}
 \foreach \x/\m in {1/{-2},3/{1},5/{1},7/{0}} {\node at (\x,1.45) {$\m$};}
 \draw[fill=black!10] (2,.02) rectangle (4,.72);
 \draw (3,.02)--(3,.72);
 \node at (2.5,.37) {$1$};
 \node at (3.5,.37) {$-1$};
 \draw[densely dotted] (2,.73)--(2,1.09);
 \draw[densely dotted] (4,.73)--(4,1.09);
\end{tikzpicture}
\caption{The error after three children has weights $(-2,1,1,0)$
on four equal children. A finer contrast with values $1,-1$ on the
halves of the second child has zero inner product with this row:
the upper weight is constant across both halves.}
\label{fig:contrast}
\end{figure}
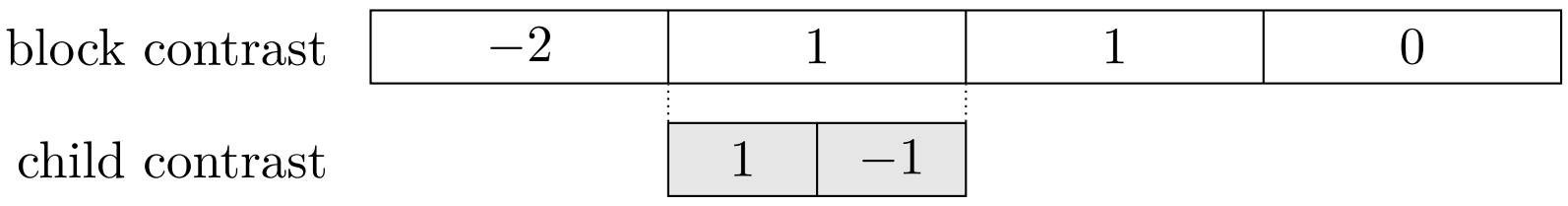

A failure is detected against the first child's displacement, not
against the child's deviation from its parent mean. Subtracting
$r$ copies of the first displacement from the sum of the first $r$
produces the needed comparison with coefficients summing to zero.
Figure~\ref{fig:contrast} shows the coefficients when $r=3$.

\begin{lemma}[A failed prediction]\label{lem:failure}
If the test fails at a child boundary in a block $I$ of length
$L=bm$, then
\begin{equation}\label{eq:failure}
                         bL<b^4E_I .
\end{equation}
\end{lemma}
\begin{proof}
Choose a coordinate $i$ and a boundary $2\le r<b$ with
$|y_{r,i}-r q_i|>m$. In $\R^b$ take $w_1=1-r$, $w_j=1$
for $2\le j\le r$, and $w_j=0$ for $j>r$. Since $q=d_1$
and $\sum_j w_j=0$, Cauchy--Schwarz gives
\begin{align*}
 m^2
 &<\left|\sum_{j=1}^b w_j(d_{j,i}-\bar d_i)\right|^2\\
 &\le \bigl((r-1)^2+r-1\bigr)
               \sum_{j=1}^b(d_{j,i}-\bar d_i)^2
 \le r(r-1)m E_I .
\end{align*}
Thus $E_I>m/[r(r-1)]\ge m/b^2=L/b^3$, as required.
\end{proof}

In the example of Figure~\ref{fig:shift} this contrast has value
$-5$, whereas $E_I=(2^2+1^2+(-2)^2)/2-1^2/8=35/8$.
In general one violating coordinate suffices: a block with misses
on several tapes has just one direct suffix. The simulator checks
\eqref{eq:test}; it need not compute a mean, a contrast or $E_I$.

\subsection{Choosing the number of children}\label{sec:summing}

The block lengths at any one level sum to the length of the whole
run. Increasing $b$ makes the linear term in \eqref{eq:nodecost}
contribute at fewer levels, at the price of the fourth power in
\eqref{eq:failure}. Write $S=\log N$. It is enough to bound every
branching factor by
$4S^{1/5}$: the fourth power is then $O(S^{4/5})$, which is
$O(S/\log S)$. We also need branching factors large enough on the
upper part of the tree to reach this depth, and we choose powers
of two so that every division is exact.

For the upper-bound tree, let $L=2^s$ be the length of a nonunit
call and set
\begin{equation}\label{eq:scale}
 u=\min\{s,\,2+\lfloor(\log s)/5\rfloor\},\qquad
 b=2^u,\qquad m=2^{s-u}.
\end{equation}
Then $2\le b\le4s^{1/5}$ and $m\ge2^s/(4s^{1/5})$.
Any fixed polynomial in $s$ is therefore $O(m)$; this accommodates
local counters without changing the scan costs.

\begin{proposition}[One complete block]\label{prop:block}
A call of $N=2^S$ rounds takes $O_{k,\Gamma}(F(N))$ steps and has
physical tape span $O_{k,\Gamma}(N)$ on each tape.
\end{proposition}
\begin{proof}
All nodes at a given level have equal lengths by \eqref{eq:scale},
and their lengths add to $N$. For large $S$, while
$s\ge\sqrt S$ the exponent drops at each descent by
\[
       u=2+\lfloor(\log s)/5\rfloor
          \ \ge\ 1+\tfrac1{10}\log S .
\]
Once $s<\sqrt S$, at most $\sqrt S$ descents remain, since $u\ge1$
at every nonleaf. Thus there are $O(S/\log S)$ internal levels.
The first term in \eqref{eq:nodecost} costs $O_{k,\Gamma}(N)$ per
level, and the $N$ leaves cost $O_{k,\Gamma}(N)$ altogether.

The largest arity $b_*$ in the tree is at most $4S^{1/5}$. Taking
one charge per failed node, \eqref{eq:failure} and \eqref{eq:energy}
give
\[
        \sum_{I\ \mathrm{failed}} b_I |I|
        < b_*^4\sum_I E_I
        \ \le\ 4^4 S^{4/5} kN
\]
when there is a failure; with no failures the cost is zero. Here
$b_I$ denotes the arity of $I$. Since $S^{4/5}=O(S/\log S)$,
both sorts of work fit the stated bound; bounded $S$ changes only
the constant. The tape spans are the allocations of
Lemma~\ref{lem:physical}.
\end{proof}

\section{The two physical heads}\label{sec:physical}

Each child uses only $O(m)$ cells of each logical tape, where $m$
is its length in rounds. An entrance is a head's starting position for a
recursive call; a guide is a marked cell used to locate a field.
The saving comes from keeping those
cells, the next incoming strip, and the child's entrance within
reach of the two heads. Visiting the stationary records of the
whole parent costs $O(L)$; the ordinary child must not make that
trip.

Lemma~\ref{lem:scan-primitives} gives the cost of the basic scans.
Appendix~\ref{app:scans} completes the proofs of
Lemmas~\ref{lem:frames}, \ref{lem:transfer} and the cost bound
in Lemma~\ref{lem:physical} by specifying the
head movements and verifying their costs. The appendix is part
of the proof of Theorem~\ref{thm:main}.

\begin{lemma}[Bounded scans]\label{lem:scan-primitives}
Suppose the two heads, the required marked fields, and any staging
space lie in already delimited spans of length at most $h$ on their
respective tapes, and all head movements stay within those spans.
A fixed number of the following operations costs $O(h)$,
including head repositioning.
\begin{itemize}
\item \emph{Copy.} Stream a marked field from one tape to the
  other, copying in forward or reversed order as specified. A
  fixed number of consecutive copies also concatenates fields.
\item \emph{Measured walk.} With a ruler of $d\le h$ marked cells
  on one tape and the other head at a known guide, walk the second
  head $d$ steps in a specified direction. A walk that must mark
  only the $d$ cells beginning at its guide stops at the last cell.
\item \emph{Staged copy.} To copy two fields on the same tape,
  transfer the source to a reserved interval on the other tape.
  Hold that head while the first goes to the destination, then
  transfer back. This also handles overlapping source and destination.
\end{itemize}
From a unary exponent $s$ at a known entrance, rulers of length
$2^s$ and $2^{s-u}$ can be built in $O(2^s)$ time for
$0\le u\le s$, allowing a fixed polynomial in $s$ for counter work.
\end{lemma}
\begin{proof}
In a copy the two heads advance together, except during repositioning.
For a measured walk, the head reading the ruler directs the steps
of the other head. A staged copy uses two such transfers and one
repositioning. To construct the rulers, double a trusted run one
length at a time, alternating tapes. The total lengths scanned
form a geometric sum. Appendix~\ref{app:scans} gives the endpoint
conventions and shows how those scans stay within the stated fields.
\end{proof}

\subsection{A frame and its ownership}

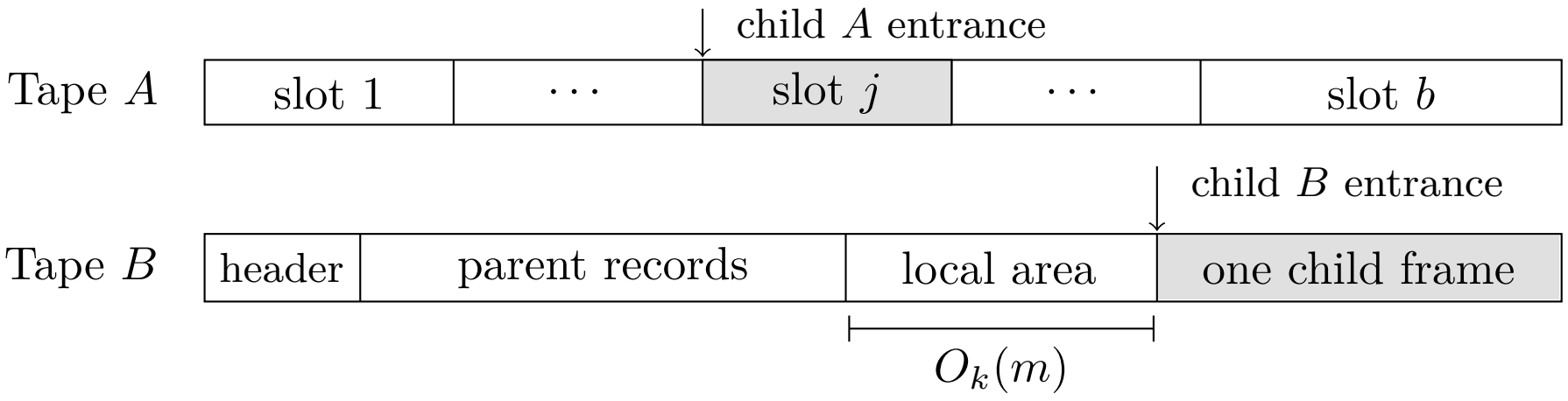
\begin{figure}[H]
\centering
\begin{tikzpicture}[x=.94cm,y=.73cm,font=\small]
 \node[anchor=east] at (-.23,2.78) {Tape $A$};
 \draw (0,2.45) rectangle (10.9,3.12);
 \foreach \x in {2.0,4.0,6.0,8.0} {\draw (\x,2.45)--(\x,3.12);}
 \draw[fill=black!12] (4,2.45) rectangle (6,3.12);
 \node at (1,2.78) {slot $1$};
 \node at (3,2.78) {$\cdots$};
 \node at (5,2.78) {slot $j$};
 \node at (7,2.78) {$\cdots$};
 \node at (9.45,2.78) {slot $b$};
 \draw[->] (4,3.65) -- (4,3.15);
 \node[anchor=west] at (4.13,3.50) {\footnotesize child $A$ entrance};
 \node[anchor=east] at (-.23,.97) {Tape $B$};
 \draw (0,.62) rectangle (10.9,1.32);
 \foreach \x in {1.25,5.15,7.65} {\draw (\x,.62)--(\x,1.32);}
 \fill[black!12] (7.66,.64) rectangle (10.88,1.30);
 \node at (.62,.97) {\footnotesize header};
 \node at (3.2,.97) {parent records};
 \node at (6.38,.97) {local area};
 \node at (9.27,.97) {one child frame};
 \draw[->] (7.65,2.02) -- (7.65,1.35);
 \node[anchor=west] at (7.78,1.86) {\footnotesize child $B$ entrance};
 \draw[|-|] (5.17,.34) -- (7.63,.34);
 \node[below] at (6.40,.34) {$O_k(m)$};
\end{tikzpicture}
\caption{The shaded parts are available to the active child. Tape $A$
has a separate slot for each child; tape $B$ has only one child
frame. The return instruction is on the parent side of the latter
boundary. Horizontal positions on different tapes are independent.}
\label{fig:layout}
\end{figure}

The layout is shown in Figure~\ref{fig:layout}. On $A$, the call
starts at the left end of $KL$ scratch cells, divided into $b$
slots of $Km$ cells for a fixed integer $K$. A child can overwrite
its whole slot, but not the components of $A$ that hold the virtual
tapes between calls or any other slot. On $B$, the call starts at
the unary header storing the exponent $s=\log L$, followed by its
$k$ stationary radius-$2L$ records in $4L+1$ columns.
A local area of length $O_{k,\Gamma}(m)$ follows. The windows,
saved strips, rulers, counters and alignment marks stay there.
Immediately after it is the entrance to a single reusable child
frame. The child's header and its records lie within $O_{k,\Gamma}(m)$
of that entrance. Its return instruction lies on the parent side.

\begin{lemma}[Reusable frames]\label{lem:frames}
From its two entrances the parent can initialize its fields and
delimit all slots in $O_{k,\Gamma}(L)$ steps. A child returns at its
entrances, from which its slot can be reinitialized in
$O_{k,\Gamma}(m)$ steps. The parent relies only on the new guides
and on fields reserved outside the child's writable scratch.
At most one child frame on $B$ is live at a time.
\end{lemma}
\begin{proof}
Use the rulers from Lemma~\ref{lem:scan-primitives} to delimit the
stationary records and local area on $B$ and then the $b$ slots
on $A$. A slot costs $O_{k,\Gamma}(m)$ to delimit, including its
counter update, and there are only a fixed number of length-$L$ scans.
Keep a copy of the short ruler in the parent's local area.
When a child returns, this protected ruler delimits the slot
to reset from the known entrance.
No traversal of the child's further $B$ workspace is needed.
Appendix~\ref{app:frames} implements initialization and return.
\end{proof}

\subsection{Preparing and serving children}

The first child is served directly from the stationary records. Its
displacements determine the windows and incoming strips for later
children. Table~\ref{tab:head-paths} records the transfers and
the work outside recursion. Here $A_j$ is the beginning of slot $j$,
and $B_p,B_c$ denote the parent and child headers.

\begin{table}[H]
\centering
\small
\setlength{\tabcolsep}{4pt}
\begin{tabular}{@{}>{\raggedright\arraybackslash}p{.165\linewidth}
 >{\raggedright\arraybackslash}p{.275\linewidth}
 >{\raggedright\arraybackslash}p{.345\linewidth}l@{}}
\toprule
Phase & Head $A$ & Head $B$ & Work \\
\midrule
Initialize and serve child 1 &
Start at $A_1$; lay out slots and use slot 1 for the direct transfer. &
Start at $B_p$; transfer through $B_c$ and return the updates to the stationary records. &
$O(L)$ once \\
\addlinespace
Prepare &
From slot 1, sweep later slots; align at $A_2$ for the first window child. &
Read incoming strips from the stationary records; end in the local area with the first windows. &
$O(L)$ once \\
\addlinespace
Enter and receive window child $j$ &
Stage in slot $j$; enter and return at $A_j$; rebuild its guides on return. &
Transfer between local windows and child records; enter and return at $B_c$. Read the saved parent instruction on return. &
$O(m)$ each \\
\addlinespace
Test and shift &
Use the current slot; end at $A_{j+1}$ if shifting and at $A_j$ if stopping. &
Stay in the local area; compare all marks before changing windows. &
$O(m)$ each \\
\addlinespace
Write back &
Measure back from the first nonemitted slot to $A_1$; read emitted slots and stage the final windows through slot 1. &
Deposit into the stationary records from the marked trailing edges. &
$O(L)$ once \\
\addlinespace
Direct suffix &
Use remaining assigned slots only after a failed test. &
Transfer between restored stationary records and the child records at $B_c$. &
$O(L)$ each \\
\bottomrule
\end{tabular}
\caption{Head paths and costs outside recursive calls. Constants depend on
$k$ and $\Gamma$. The final return to $A_1,B_p$ costs $O(L)$ whether or
not there is a direct suffix.}
\label{tab:head-paths}
\end{table}

\begin{lemma}[Preparation and local transfers]\label{lem:transfer}
Preparing the strips and first windows after the first child takes
$O_{k,\Gamma}(L)$ steps. A child served from windows requires
$O_{k,\Gamma}(m)$ steps outside its recursive call, including the
return transfer, the boundary test and any shift.
\end{lemma}
\begin{proof}
For each virtual tape, the first child's entry and returned head marks
give the signed displacement and the unary length $a_i$ of its incoming
strip. Copy that length to the relevant slots on $A$. For each logical
tape, the source
cells in \eqref{eq:fresh} are consecutive in scan order. Traverse
them once on $B$ while depositing the pieces in successive slots
on $A$. Making the first windows and placing the eventual writeback
guides takes only a fixed number of additional parent scans.
Thus preparation costs $O_{k,\Gamma}(L)$.

Before descent into child $j$, move its incoming strips out of
its $A$ slot into protected local fields on $B$. The child record
is a staged copy from the current window. After the child returns,
reinitialize the slot and use it to copy the updated record back.
The windows, child records, and staging space stay in the two
local spans. The boundary test uses the short ruler to compare
all actual marks before any shift. On a shift, append the saved
strip to the retained part of the window and put the departing
symbols in slot $j$. Lemma~\ref{lem:scan-primitives} bounds each of
these local scans and repositionings. Appendix~\ref{app:transfers}
gives the guides, ordering and protected fields used by each transfer.
\end{proof}

\subsection{Writeback and the cost of a call}

The invariant of Lemma~\ref{lem:window} is now split across both
physical tapes: slots on $A$ contain the emitted, updated prefixes;
the local windows on $B$ contain the rest of the changed interval
and the actual head marks. The stationary records on $B$ can be
restored by one pass over these two sources, before a direct suffix
if one is needed.

\begin{proof}[Proof of Lemma~\ref{lem:physical}]
The unit call reads and updates the five-cell records in constant
time. For a longer call, initialization, the first direct child
transfer, and preparation cost $O_{k,\Gamma}(L)$ in all. There
are at most $b-1$ local transfers, which by
Lemma~\ref{lem:transfer} cost $O_{k,\Gamma}(bm)=O_{k,\Gamma}(L)$.

At writeback, move from the first nonemitted slot to the start
of the frame by measured walks. In scan order, copy the emitted
prefixes to the stationary records and follow them with the final
windows. Lemma~\ref{lem:scan-primitives} bounds the passes, using the
stored slot count for the measured walks. No search extends beyond
the parent spans. A failed prediction may require up to $b$ further
direct transfers at $O_{k,\Gamma}(L)$ apiece. The final return to the two entrances
costs $O_{k,\Gamma}(L)$. The writeback, direct transfers and return
paths are implemented in Appendix~\ref{app:writeback}.

Each child stays in its allotted slot on $A$ and all the siblings
reuse one child frame on $B$. If $S_B(L)$ is the required span on
$B$, then $S_B(L)\le C_1 L+S_B(m)$. Because $m\le L/2$, summing
the geometric series gives $S_B(L)=O_{k,\Gamma}(L)$. The invariant
of Lemma~\ref{lem:window} then identifies the rounds served and
the returned records, completing the induction on $L$.
\end{proof}

\section{A single simulator for every prefix}\label{sec:epochs}

A block cannot know where a computation will halt. Rather than make
the source supply a time bound, keep the long-lived tape contents
in their original coordinates between consecutive blocks of lengths
$1,2,4,\ldots$. These blocks have fixed endpoints in time, independent
of all commands. If a prefix ends in the middle of an epoch, we may
extend it to a complete epoch for the time estimate: because the
simulation is online, none of the physical steps already taken
depends on the extension.

\begin{proof}[Proof of the upper bound in Theorem~\ref{thm:main}]
On $A$ reserve one permanent symbol and head-mark component per
virtual tape, disjoint from the scratch components used by calls.
Decode an ordinary input symbol as that symbol on the first virtual
tape with the other components empty. Put the $k$ head marks at
the origin. This initializes the simulation without a scan to the
far end of the input.

An epoch of length $N$ starts after $N-1$ rounds, so its entry marks
are at distance at most $N-1$ from the origin. The radius-$2N$
records to be loaded therefore lie within $[-3N,3N]$. Mark this
bounded region with fresh guides using a ruler on $B$, locate each
of the $k$ marks, and record the beginning of its interval. For
each track in turn align $A$ to this beginning and $B$ to the
first column of the new record; a synchronous scan loads symbols in
increasing coordinate order. Install the epoch header and use the
same $A$ scratch entrance at the origin for every epoch. At the
end reverse the transfers at the recorded beginnings, replacing
the symbols and marks in these intervals only. Permanent coordinates
outside remain undisturbed. The length rulers, copies, and return
to the two origins cost $O_{k,\Gamma}(N)$; any long input beyond
the marked interval remains unread. The temporary alignment guides
on $A$ survive because they belong to reserved epoch components.

Fix a prefix ending with round $T$ in the epoch of length $N$.
Extend the source by any valid commands to the end of this epoch.
Earlier physical transitions do not change, since every report and
every choice of a scan uses only the commands already received.
Proposition~\ref{prop:block} therefore bounds even a partly
completed epoch by the cost of a full one. We have $N\le T$ and
the sum of all epoch lengths through $N$ is $2N-1<2T$. Epochs
shorter than $\sqrt T$ cost $O_{k,\Gamma}(\sqrt T\log(T+2))$
altogether by geometric summation. For larger epochs of length $L$,
$\log\log(L+4)$ is bounded below by a positive constant times
$\log\log(T+4)$; their total cost is $O_{k,\Gamma}(F(T))$.
The first sum fits this bound as well. Through round $T$ the
physical heads remain within $O_{k,\Gamma}(N)$ cells of their
original positions, giving the claimed visited space.
\end{proof}

For a bound in terms of the scan program, let $\Lambda_0$ dominate the
constant $C_1$ of Lemma~\ref{lem:physical}, the cost of a leaf, and
the coefficient of $N$ in the epoch overhead. For sufficiently large
$S$, there are at most $12S/\log S$ internal levels and
$S^{4/5}\le S/\log S$. The explicit sum in the proof of
Proposition~\ref{prop:block} then bounds the entire epoch by
$\Lambda_0(14+256k)NS/\log S$. Since $S/\log S$ is eventually increasing,
summing the epoch lengths gives, for all sufficiently large $T$,
the admissible coefficient $4\Lambda_0(14+256k)$ of $F(T)$. Enlarging this
constant over a finite initial range covers all $T\ge1$.

\section{Reading independently placed strings}\label{sec:lower}

The upper bound serves many logical heads by predicting which cells
they will need. To obtain a lower bound one must keep their positions
uncertain at many scales \emph{on the same input}. We do so with the
store product of Section~\ref{sec:model}. Time is counted through the
last reply, including the time to load the stores.

\begin{theorem}[Binary stores on ordinary tapes]\label{thm:stores}
Fix $p\ge2$, $\kappa=p+1$ and $0<\gamma\le1/2$. Let $M$ be a staged
online transducer (Section~\ref{sec:model}) with $p$ ordinary work
tapes, and suppose that on every fixed word of commands
to $\kappa$ binary pushdown stores, each reply tuple of $M$ is correct
with probability at least $1/2+\gamma$. For every sufficiently large
$T$ some word of $T$ commands has expected cost at least $c_M F(T)$
for a constant $c_M>0$. The optimal worst-case expected time is
therefore $\Theta(F(T))$, attained deterministically on two tapes.
\end{theorem}

Lemma~\ref{lem:trailing-input} extends the bound to one-way input
heads that may trail the replies but cannot consult the next command
until after the current reply.

\subsection{Balanced changes of rate}

Let $N=2^S$ be the largest power of two with $2N\le T$, so
$T/4<N\le T/2$. In the first $N$ stages push independent uniform
$N$-bit strings $x_1,\ldots,x_\kappa$, one per store, in reverse
order. Their bits will emerge as $x_i(1),x_i(2),\ldots$. Next come
$N$ query stages consisting solely of pops and tests, followed by
$T-2N$ stages of tests. The schedule is independent of the bits.

The purpose of the query schedule is to vary the starts of reads
inside every block while fixing the number of symbols read by its
end. At one level, increasing the pop rate in the first half and
decreasing it by the same amount in the second produces exactly
this effect. Repeating the construction within the children,
with independent choices on each store, gives the desired
uncertainty at each level.

The query tree is independent of the upper-bound recursion.
Here $N=2^S$ counts the query stages, not all $T$ stages.
We again write $b$ for the number of children and $m$ for the
length of a child, so a parent has length $bm$. In the upper
bound the branching factor depended on the parent's length;
here $b$ is fixed throughout the query tree and $m$ varies with
the level. The depth is $H$. The factor $D$ determines the time
cutoffs (proportional to the lengths of a child and its parent),
and $R$ is the number of possible starting windows on each store.
The branching factor must be large compared with the losses
introduced by the cutoff. Put
\[
  D=2^{\lceil\log S\rceil},\qquad P=2p+4,\qquad
  b=D^P,\qquad R=b/D,\qquad
  H=\left\lfloor\frac{S}{2\log b}\right\rfloor .
\]
Divide the $N$ query stages into $b$ equal children recursively for
$H$ levels. Each leaf has length $n_0=N/b^H\ge\sqrt N$; for
sufficiently large $N$ this power of two is divisible by both $4b$
and $64$. At the root prescribe a rate of $1/2$ pops per stage on
each store. An internal node $v$ with rate vector $r_v$ receives a
label $z_v$ uniform in $\{0,\ldots,R-1\}^{\kappa}$, independently of
all other nodes. Its first $b/2$ children have rates
$r_v+z_v/(4b)$, its remaining children $r_v-z_v/(4b)$. Along a
path the total change is at most $H/(4D)\le1/4$, so all rates are
in $[1/4,3/4]$. In a leaf execute each store's prescribed number of
pops first, then tests. The denominator of every rate divides $4b$;
all counts are integers. The two changes cancel between the halves,
so the pop count of every node equals its length times its rate,
regardless of all labels inside it.

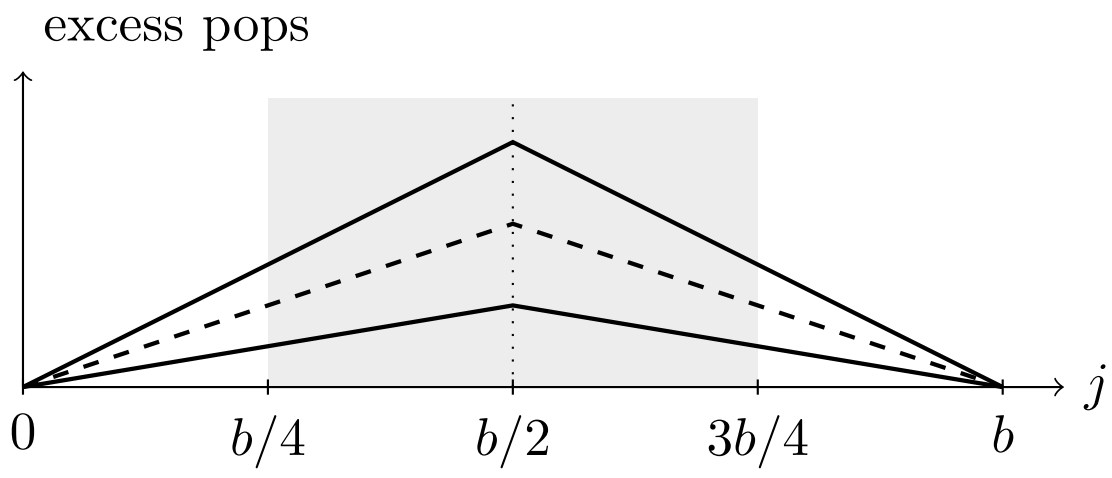
\begin{figure}[H]
\centering
\begin{tikzpicture}[x=.81cm,y=.72cm,font=\small]
\fill[black!7] (2,0) rectangle (6,2.65);
\draw[->] (0,0)--(8.5,0) node[right] {$j$};
\draw[->] (0,0)--(0,2.9) node[above right] {excess pops};
\foreach \x/\n in {0/0,2/{b/4},4/{b/2},6/{3b/4},8/b}
 {\draw (\x,.07)--(\x,-.07) node[below] {$\n$};}
\draw[dotted] (4,0)--(4,2.65);
\draw[thick] (0,0)--(4,.75)--(8,0);
\draw[thick,dashed] (0,0)--(4,1.5)--(8,0);
\draw[thick] (0,0)--(4,2.25)--(8,0);
\end{tikzpicture}
\caption{The change in cumulative pop count at child boundaries for
three positive labels on one store. In the shaded middle half,
successive labels separate the starting indices by at least $m/16$.
All labels give the same count at the right endpoint.}
\label{fig:pop-rates}
\end{figure}

Fix a node $v$ of length $bm$ and number its children $j=0,\ldots,b-1$.
Condition on labels outside its subtree. For each $i$ both the
number $s_{v,i}$ of pops before $v$ and its rate $r_{v,i}$ are now fixed.
In child $j$ the first bit popped from store $i$ has index
\begin{equation}\label{eq:start-window}
 1+s_{v,i}+jm r_{v,i}
      +\min(j,b-j)\frac{m z_{v,i}}{4b}.
\end{equation}
Indeed the excess pop count relative to the parent rate rises until
the middle boundary and then falls at the same rate
(Figure~\ref{fig:pop-rates}). Call the children with $b/4\le j<3b/4$
middle children. For them, consecutive values of $z_{v,i}$ shift the
index by at least $m/16$. Set
$\ell=m/16$. The $R$ possible length-$\ell$ windows beginning
at~\eqref{eq:start-window} are disjoint within each string, and the
$R^\kappa$ tuples of windows are equally likely. No store can
underflow: exactly $N/2$ of its $N$ bits are popped in the whole tree.

We select replies at positions where \emph{every} store pops.
These are the replies that a decoder will try to reconstruct. In the
first $\ell$ slots of the child, take the first
$\nu=m/64$ slots lying in the initial quarter of a leaf. There are
enough: the prefix starts at a leaf boundary, each whole leaf
contributes a quarter, and the first $\tau$ slots of any remaining leaf
contribute at least $\tau/4$. These slots do not depend on labels.
On a particular store their replies select $\nu$ distinct offsets in
the length-$\ell$ window; the offsets may depend on the finer
schedule. The next estimate allows a proposed reconstruction to choose
its own offsets.

\subsection{How many windows fit one description?}

A short description will be allowed to contain an additional
small amount of information about a window. Even with this advice,
a fixed description cannot match many disjoint random windows:
for each window it specifies a finite list of guesses, and the
bits in the disjoint windows are independent. We first quantify
this fact for an arbitrary decoder; the next subsection constructs
the descriptions from the actual contents of the physical tapes.

Write $\theta=1/2-\gamma/2$ and $\alpha=\gamma^2/512$. A guess
consists of $\nu$ distinct offsets in $[0,\ell)$ and one bit per
offset. It matches a window if at most $\theta \nu$ guessed bits are
wrong. We need a uniform estimate over descriptions, since the
previous contents of the physical tapes may encode the input.

\begin{lemma}\label{lem:window-list}
Fix $c_1>0$ and a decoder independent of the data strings. Given
$(T,m,i,\mathcal W)$ and an auxiliary binary string of length at most
$\alpha m$, it returns one guess or nothing. Set
$C_2=\lceil(c_1+2)/\alpha\rceil$. Except on a set of data of probability
at most $\eta_N=\kappa S\,2^{1-2D\sqrt N}$, the following holds
for every child length $m$, coordinate $i$, and description $\mathcal W$ of
at most $c_1Dm$ bits: allowing all auxiliary strings, the decoder
cannot match $C_2D$ pairwise disjoint length-$\ell$ windows of $x_i$.
\end{lemma}
\begin{proof}
For a fixed guess on a uniform window, agreements minus disagreements
are the sum of $\nu$ independent uniform signs. A match needs the sum
to be at least $\gamma \nu$. For one sign $Z$,
$\mathbb E e^{uZ}=\cosh u\le e^{u^2/2}$; the coefficient inequality
follows from $(2d)!\ge 2^d d!$. Applying Markov's inequality to
the exponential with $u=\gamma$ bounds the match probability by
$e^{-\gamma^2 \nu/2}\le2^{-4\alpha m}$. Taking the union over the
fewer than $2^{\alpha m+1}$ auxiliary strings gives probability at
most $2^{1-3\alpha m}$ for each fixed $\mathcal W$ and window location.

For a fixed $\mathcal W$, the set of all guesses is fixed. Whether one of
them matches depends only on the bits in the specified window;
these events are independent on disjoint windows, even though the
successful guesses may be different. There are at most $N^{s_{\mathrm{list}}}$ ordered
lists of $s_{\mathrm{list}}=C_2D$ starts and fewer than $2^{c_1Dm+1}$ descriptions.
For fixed $m,i$ the probability of an exception is at most
\[
 2^{c_1Dm+1+s_{\mathrm{list}}(S+1-3\alpha m)}\le 2^{1-2Dm},
\]
since $S+1\le\alpha m$ for all sufficiently large $N$. Sum over at
most $\kappa S$ choices, using $m\ge n_0\ge\sqrt N$.
\end{proof}

\subsection{Decoding from the tape contents at parent entry}

On a fixed input the machine may use a variable number of random
bits before each answer. Assign a fresh independent row of fair
coins to each answer ordinal, starting a new row immediately after
the preceding answer. At each request the next coin is independent of
the finite computation so far; thus this construction has the same
joint law of outputs and running time as a single stream. With the
table $\omega$ fixed, a decoder can reproduce these coins given the
ordinal, without specifying how many coins the machine used before
the child began. For each fixed table Lemma~\ref{lem:window-list}
bounds the chance of exceptional data by the same $\eta_N$. Hence
$\Pr_{x,\omega}(x\text{ exceptional for }\omega)\le\eta_N$.
No string is required to work for all tables. If any fixed word has
infinite expected prefix cost the lower bound on that horizon holds
already. Otherwise almost every table yields finite runs on all the
finitely many words at that horizon.

Assign transitions to the interval from the preceding output
(exclusive) through the current one (inclusive), starting at time
zero for the first output. Count a visit at the work-tape cell scanned by the transition,
before the head moves. Write $t_v,t_j$ for the time spent in a parent and a
particular middle child, respectively. Let $\rho(v,j)$ count, over
all physical tapes, the cells visited both in the child and in
earlier children of that parent. Each of those two time spans is
contiguous, so on any one tape the shared cells form an interval,
possibly empty. Choose $\beta\ge1$ bits per physical tape symbol and put
\[
 \delta=\frac{\alpha}{4(p\beta+1)}.
\]
Call the child accurate if at most $\theta \nu$ selected reply tuples
are incorrect. An accurate tuple sequence makes at most $\theta \nu$
errors on each coordinate.

We will count the possible hidden starting positions in four steps.
First fix the data, the coins and the labels outside the parent;
its entry configuration is then fixed. Round the entry locations
of the physical heads, and describe the corresponding tape
intervals as they were at parent entry. A short patch of cells
changed by earlier children and the command schedule suffice
to reconstruct the child's computation. Finally apply the
window-list estimate on each of the $p+1$ stores and sum over
the at most $(2b+3)^p$ rounded placements. This counts the event
of small resource use without conditioning the hidden positions
on that event.

\begin{lemma}\label{lem:fast-child}
At any given parent and middle child the probability that the child is
accurate and that
\begin{equation}\label{eq:child-resources}
 t_v\le D b m,\qquad t_j\le Dm,\qquad \rho(v,j)\le\delta m
\end{equation}
is $o(1)$ uniformly over parents and levels in the staged model.
\end{lemma}
\begin{proof}
Fix a coin table, nonexceptional strings, and all labels outside
$v$'s subtree. If the first command of $v$ has ordinal $\iota+1$,
its stage begins just after reply $\iota$. At parent entry the
machine has seen no input from the subtree, so its configuration is
fixed. We count choices of $z_v$; we do \emph{not} condition its
distribution on~\eqref{eq:child-resources}.

Take the entry head on each physical tape as origin. If
\eqref{eq:child-resources} holds, round the head coordinate at child
entry down to a multiple $\xi$ of $Dm$. There are at most $2b+3$
choices for $\xi$ per tape. Unit moves keep all child visits in
$[\xi-Dm,\xi+2Dm]$. The description $\mathcal W$ gives the contents of these
$p$ intervals \emph{at parent entry}, in order, without absolute
addresses. For fixed parent-entry contents there are at most
$(2b+3)^p$ such descriptions. Each has length at most $c_1 Dm$,
where $c_1=4p\beta+\kappa+4$ suffices for large $N$. This
also leaves room for a mode bit in Appendix~\ref{app:early}.

Besides the description, the decoder receives the child entry control,
the start ordinal, run length and head offsets within their intervals.
It also receives, on each tape, the endpoints of the shared interval
(or an empty flag) and the contents of its cells at child entry.
These fields require $\beta\rho(v,j)+O_M(S)$ bits: coordinates are
relative within intervals of length $3Dm+1$, and an ordinal is at
most $T$. Finally give the $\kappa$ pop counts for each leaf
meeting the child's command range and its first leaf index. These
counts specify every command and all selected offsets. They cost
$O_M((S+1)(2+m/n_0))=o(m)$ bits, uniformly over $m\ge n_0$.
Thus all advice fits in $\alpha m$ bits; the part storing shared
symbols costs at most $\beta\delta m\le\alpha m/4$.

Patch $\mathcal W$ with the supplied child-entry symbols. A cell read
by the child that was not visited by an earlier sibling has its
parent-entry symbol at child entry. Thus every first read sees
the correct initial symbol, and the decoder tracks all subsequent
writes. Induction on transitions reproduces the replies with the
designated coin rows. The decoder returns the bits of coordinate
$i$ at the selected stages and their offsets. Invalid fields, reads
outside the supplied intervals and invalid offset lists can be
rejected. On an accurate child this guess matches its window.

For one $\mathcal W$, Lemma~\ref{lem:window-list} permits fewer than $C_2D$
of the $R$ disjoint candidate windows in each coordinate, regardless
of the advice or finer labels. Hence at most $(C_2D)^\kappa$ choices
of the vector $z_v$ work for this $\mathcal W$. Averaging the count over the
conditioning, the probability of the event in the lemma is bounded by
\begin{equation}\label{eq:rare}
 \epsilon_N=\eta_N+
 \frac{(2b+3)^p(C_2D)^\kappa}{R^\kappa}
 =\eta_N+O_M(D^{2\kappa-P})=o(1).
\end{equation}
Here $R=b/D$, $b=D^P$, and $\kappa=p+1$:
the extra independent logical position contributes a factor $1/b$
before the $D^{2\kappa}$ overhead. Their product is $D^{-2}$.
\end{proof}

In the staged model the first query command is made available in the
first query stage. At each depth the child containing that stage is
child~$0$ of its parent, never a middle child. The decoder has the
scheduled command at each stage whether or not the machine uses it,
so no crossing exception is needed.

\subsection{Charging a physical visit only once}

An accurate child must either take substantial time itself, belong
to a parent taking substantial time, share many cells with earlier
siblings, or fall into the rare event of
Lemma~\ref{lem:fast-child}. At any single depth the first two
costs are controlled by the total running time. To sum over all
depths, we need a stronger estimate for shared cells: each
pair of consecutive visits will contribute at just one node.
The overlap argument of Paturi et al.~\cite[pp.~90--91]{PSSN}
counts pairs formed by a visit and the next visit to the same
cell. Their internal overlap maximizes, within an interval, the
number of such pairs straddling one cut; their argument uses these
maximizing cuts in a family of weight-balanced intervals. Here the
same visit pairs are assigned directly to nodes of the query tree.
Related tree-based accounting is used for information transfer in
cell-probe data structures~\cite[\S5.1]{PD} and for consecutive
accesses in online oblivious RAM lower bounds~\cite{LN}.

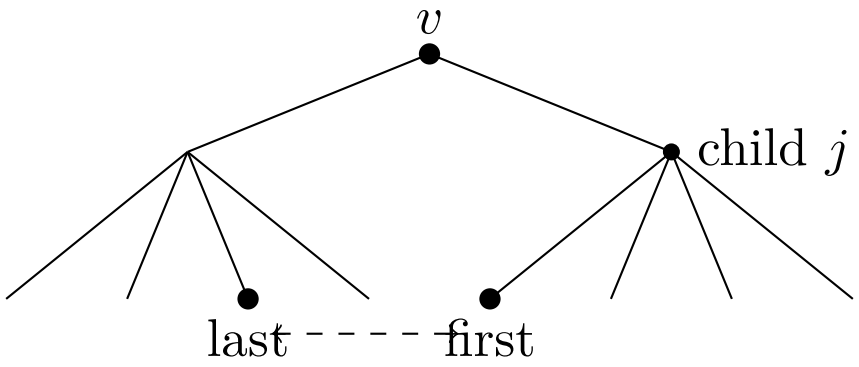
\begin{figure}[H]
\centering
\begin{tikzpicture}[x=.8cm,y=.72cm,font=\small]
\draw (3.5,2.25)--(1.5,1.35) (3.5,2.25)--(5.5,1.35);
\foreach \x in {0,1,2,3} {\draw (1.5,1.35)--(\x,0);}
\foreach \x in {4,5,6,7} {\draw (5.5,1.35)--(\x,0);}
\fill (3.5,2.25) circle(2pt) node[above] {$v$};
\fill (5.5,1.35) circle(1.6pt) node[right=1pt] {child $j$};
\fill (2,0) circle(2pt) node[below] {last};
\fill (4,0) circle(2pt) node[below] {first};
\draw[<->,dashed] (2.2,-.32)--(3.74,-.32);
\end{tikzpicture}
\caption{Two consecutive visits to one physical cell. Its first visit
in child $j$ and its last visit in earlier siblings have query leaves
in different children of $v$. Only two child subtrees and sample leaves are shown. The pair
identifies the charging parent even after further subdivision.}
\label{fig:visits}
\end{figure}

For a cell shared by a child $j$ of $v$ and the preceding siblings,
pair the first visit in $j$ with the last visit in those siblings.
These are consecutive visits to the same cell on the same tape.
The least common ancestor of their query leaves is $v$, and the
later leaf identifies $j$ (Figure~\ref{fig:visits}). A pair cannot
be charged again, so a single inequality counts the charges across
all levels. Since each transition contributes at most $p$ visits,
the total prefix time $t$ satisfies
\begin{equation}\label{eq:once}
           \sum_{v,j}\rho(v,j)\le pt .
\end{equation}

\begin{proof}[Proof of Theorem~\ref{thm:stores}]
Let $G$ be the sum of the lengths of accurate middle children over
the whole tree. On any fixed input the expected number of errors
among the $\nu$ selected tuples is at most $(1/2-\gamma)\nu$. Markov's
inequality gives probability at least
\[
 \zeta=1-\frac{1/2-\gamma}{1/2-\gamma/2}
       =\frac{\gamma}{1-\gamma}
\]
of an accurate child. Middle children cover $N/2$ slots at every
depth. Thus $\mathbb E G\ge\zeta NH/2$, without any independence of
errors. For a fixed run, parents violating $t_v\le D b m$ cover at
most $t/D$ slots at a given depth, and children violating $t_j\le Dm$
cover at most another $t/D$. Over \emph{all} depths the length of
children with $\rho(v,j)>\delta m$ is at most $pt/\delta$
by~\eqref{eq:once}. For the remaining children use~\eqref{eq:rare}.
This gives
\[
 \frac{\zeta NH}{2}\le\mathbb E G
 \le \left(\frac{2H}{D}+\frac{p}{\delta}\right)\mathbb E t
            + NH\epsilon_N.
\]
Since $H\le D$ and $\epsilon_N\le\zeta/4$ for all sufficiently
large $N$, the distributional mean is at least
$\zeta NH/[4(2+p/\delta)]$. Now
$N>T/4$, $S\ge\tfrac12\log T$, $H\ge S/(4P\log D)$, and
$\log D\le2\log\log T$ eventually. In particular the maximum,
over fixed words, of the expected time over coins is at least
\[
  \frac{\zeta}{256P(2+p/\delta)}\,
             T\frac{\log T}{\log\log T}.
\]
This argument applies at every sufficiently large horizon. For
zero-error computation take $\gamma=1/2$. The deterministic upper
bound for the store product was given in Section~\ref{sec:model}.
\end{proof}

\paragraph{Whole-transcript correctness.}
The same estimate holds under a different guarantee: suppose that
for every fixed input the \emph{entire transcript} is correct with
probability at least a fixed $\psi>0$. In the list estimate take
$\gamma=1/2$; a perfectly correct transcript makes every child
accurate. Thus $\mathbb E G\ge\psi NH/2$, and the upper estimate
for $G$, with $\zeta=\psi$, gives the lower bound.

\paragraph{Transfer to tape reports.}
A generic simulation of a stack might assemble a reply from several
tape reads. For a machine that sometimes errs, separate probability
guarantees for those reads need not give the same guarantee for the
assembled tuple. The hard words above have a simpler implementation:
\emph{one} post-move report contains every bit required at that stage.

\begin{proof}[Proof of the lower bound in Theorem~\ref{thm:main}]
Keep one virtual head at the first free cell above each stack and
choose two distinct symbols of $\Gamma$ for its bits. Hold unused
tapes stationary. A push writes its given bit and moves right; a pop
writes a dummy bit in the free cell and moves left. The new scanned
symbol is the popped bit, and its cell is now free. A test writes a
dummy in the free cell and stays. On the hard family every test is
of a nonempty store, so its reply is $1$, and a push echoes its input.
Consequently the whole answer is a function of the command and a
\emph{single} post-move tape report. All tape actions are functions
of commands alone, even if the simulator reports a wrong symbol.

Compose this fixed controller with $M$. It need only be correct
on the support of the hard distribution: the proof of
Theorem~\ref{thm:stores} uses accuracy only there. On each such fixed
word and at each stage, success on the designated report suffices
for success on the stack tuple. By Lemma~\ref{lem:ports}, the first
$T-1$ post-move reports require at most $T$ pre-move rounds, with
constant work per transition and $O(T)$ interface work; in the last
round one can supply a fixed dummy action. The worst expected
tape time for $T$ rounds must therefore be $\Omega(F(T-1))-O(T)
=\Omega(F(T))$. The transfer uses no unknown input length or
answer-dependent tape commands.
\end{proof}

\paragraph{The error threshold for the store product.}
At tuple success probability $1/2$, constant work per command on
$p$ tapes suffices: maintain $p$ stores exactly and omit the last.
Echo its pushes and guess its other answers with one fair coin.
Thus the positive advantage in Theorem~\ref{thm:stores} cannot be
removed for this product. With a marginal guarantee, if every bit has
error at most $e$ and $\kappa e<1/2$, a union bound supplies a
fixed tuple advantage. At $e=1/(2\kappa)$ choose one store
uniformly at initialization and omit it. Each bit has error at most
$1/(2\kappa)$, although all but one of the stores are answered
exactly. The choice among a fixed number of stores takes constant
expected time, so this procedure is linear in expectation.

\section{The deterministic time hierarchy}\label{sec:hierarchy}

Write $\DT(f)$ for the languages decided in $O(f(n))$ time by
deterministic multitape machines with the input on one of their tapes.
The tape count is finite and fixed for each decider. For $f(n)\ge n$,
this gives the same class as a separate read-only input tape: one
direction copies the input to a work tape in $O(n)$ time, and the
other reserves a tape and never writes to it. In a diagonalization, the interpreter must work with one fixed
number of heads even though the machines it must contradict may
have arbitrarily many tapes. To spend only constant time per
interpreted transition, it is enough to reduce all those machines
to a fixed tape count before encoding them. Theorem~\ref{thm:main} supplies a
two-tape representative for every decider, so the interpreter need
only spend a description-dependent constant per \emph{simulated}
transition. This is the point where tape reduction enters the
classical diagonalization~\cite{HartmanisStearns,HS}; see
also~\cite[\S3.1]{AB}.

For an integer time bound $g(n)\ge n$, use the following
constructibility condition: a fixed multitape machine, on $1^n$,
produces a string of $g(n)$ marks in $O(g(n))$ time. In particular
an exact $g(n)$-step clock suffices, by writing a mark at each step.

\begin{theorem}[Unrestricted tape count]\label{thm:hierarchy}
Let $f,g$ be positive integer time bounds, $f(n)\ge n$, and
suppose $g$ satisfies the constructibility condition above. If
$F(f(n))=o(g(n))$, then $\DT(f)\subsetneq\DT(g)$.
\end{theorem}
\begin{proof}
Encode two-tape machines by binary descriptions $e$. Construct
a decider $\mathcal D$ on a fixed number of tapes. Given an input $x$ of
length $n$, retain $x$, form $1^n$, and construct the unary clock
of length $g(n)$. Within the next $g(n)$ physical steps parse a
prefix $1^{|e|}0e$ of $x$; if valid, run the machine it describes
on \emph{all of $x$}, not just on the suffix. If it decides before
timeout, give the opposite answer. Invalid descriptions and timeouts
are rejected. The clock head advances once per interpreter step,
including steps spent parsing or initializing; it does not wait for
the completion of an interpreted transition. Thus $\mathcal D$ takes $O(g(n))$
time even when the description in the input is long.

For a fixed valid $e$, give the interpreter separate tapes for its
copy of the transition table and its two encoded working tapes; the
state and temporary fields need only a further fixed number of tapes.
With $e$ fixed, a tape symbol has fixed block width. Uninitialized
blocks stand for blanks. Preparing these two tapes with input $x$
costs $O_e(n+1)$; consulting the table, changing the two blocks, and
stepping to their neighbors cost $O_e(1)$ per transition. These
constants may depend on $e$ even though the clock enforces the
time bound for $\mathcal D$ uniformly.

If $\mathcal D$'s language were in $\DT(f)$, substitute the transitions of
an $f$-time decider into Theorem~\ref{thm:main}. This gives a fixed
two-tape description $e$ deciding the same language in
$O_e(F(f(n)))$ steps: for each fixed $c\ge1$, the ratio
$F(ct)/F(t)$ stays bounded, and a halted computation can be
extended by stationary rounds. For every sufficiently large $n$,
there exists a length-$n$ input with prefix $1^{|e|}0e$. On such
an input the setup and interpretation take
$O_e(n+F(f(n)))=o(g(n))$ time, because $n\le f(n)$. The clock
therefore permits $\mathcal D$ to give the opposite of its own answer.
Finally, $f=O(g)$ gives the inclusion.
\end{proof}

The following regular example illustrates the criterion. As the
padding argument below shows, this particular linear-time separation
is already a consequence of the classical hierarchy. The gain in
Theorem~\ref{thm:hierarchy} is the direct statement for arbitrary
$f$. To use the criterion in this example, we construct an integer
clock without assuming constructibility of real-valued logarithms. For an integer $y\ge1$ let
$\bits(y)=1+\lfloor\log y\rfloor$. Put
\[
 J_n=\bits(n),\qquad V_n=\bits(J_n),\qquad
 \lambda_n=\min\{\lambda\in\Z_{\ge1}:\lambda^2V_n\ge J_n^2\}.
\]
Writing $n$ in binary from unary input takes $O(n)$ time: hold the
low-order end of a counter fixed, propagate carries on increments,
then rewind. Bit position $r$ is reached at most
$1+n/2^r$ times, so both directions of head travel sum to $O(n)$.
The three short integers can then be found in time polynomial in
$J_n$, hence $O(n)$; for example test successive $\lambda\le J_n$.
Write one run of $\lambda_n$ marks for each input mark, rewinding a
template between successive copies. This constructs $g(n)=n\lambda_n$
in $O(n\lambda_n)$ time.

Since $J_n/\sqrt{V_n}\le \lambda_n<J_n/\sqrt{V_n}+1$, this $g$ has
order $n\log(n+2)/\sqrt{\log\log(n+4)}$, while $F(n)=o(g(n))$.
Taking $f(n)=n$ in Theorem~\ref{thm:hierarchy} gives
\[
          \DT(n)\ \subsetneq\
          \DT\!\left(\frac{n\log(n+2)}
                           {\sqrt{\log\log(n+4)}}\right).
\]
\paragraph{Comparison with padding.}
For a fixed positive integer $a$, put
$\Psi_a(n)=n\min\{z\in\Z_{\ge1}:z^{3a}\ge J_n^2\}$.
This bound is monotone. For any language in
$\DT((\Psi_a\circ\Psi_a)^a)$, pad $x$ to $1^n0x0^{\Psi_a(n)}$,
where $n=|x|$. The padded language belongs to $\DT(\Psi_a^a)$:
on a candidate of length $n'$ the parsed $n$ is at most $n'$,
so checking the format, including the padding length, costs
$O(\Psi_a(n'))$. A valid input has length
$n'=2n+1+\Psi_a(n)$, and the original decider takes
$O(\Psi_a(n')^a)$ time by monotonicity.
If $\DT(n^a)=\DT(\Psi_a^a)$, writing the padding and using an
$O((n')^a)$-time decider would put the original language in
$\DT(\Psi_a^a)=\DT(n^a)$. The classical hierarchy excludes this
collapse: $\Psi_a(n)^a$ has order $n^a(\log n)^{2/3}$ and
$(\Psi_a(\Psi_a(n)))^a$ has order $n^a(\log n)^{4/3}$. These
bounds are constructible by the same integer calculation and
successive unary copying. Taking $a=1$ gives the displayed
linear-time separation already, since $\Psi_1=o(g)$.
Theorem~\ref{thm:hierarchy} instead gives a direct criterion for
arbitrary $f$; the full $f=o(g)$ hierarchy for the union remains open.

\section{Open problems}

The cumulative lower bound forces a round of length
$\Omega(\log T/\log\log T)$ on a worst-case deterministic input;
it does not give a matching upper bound on the longest round.
What is the optimal worst-case delay? The restriction $p\ge2$
also matters: for ordinary deterministic tapes the worst-case online
reduction to a single tape can require quadratic time
\cite[p.~533]{HS}.

The online lower bound requires replies throughout the computation.
It leaves open whether a faster offline tape reduction, or a method
not using tape reduction, gives the tight arbitrary-bound hierarchy
for the union over tape counts.

\section*{AI assistance}
Several AI models were used in exploring constructions, checking finite
cases, and assisting with proof development. The author has verified the
results and takes responsibility for them.

\appendix
\section{Implementation of the scan primitives}\label{app:scans}

The call protocol uses two entrance positions as a return address
and a protected instruction on the parent side of the child frame.
We first specify the ownership and return invariants, then describe
the bounded scans, frame construction and the two kinds of child
transfer. The final writeback restores the stationary record and
brings the heads to the caller's required positions. These operations
supply every movement charged in the physical cost bound.

Write $A_j$ for the beginning of slot $j$ of a call of length
$L=bm$, and $B_p,B_c$ for its own header and the reusable child
header. Table~\ref{tab:track-owners} specifies what can change during
a call. A component on the other side of a frame boundary may be
scanned by its owner; it is not workspace for the callee.

\begin{table}[H]
\centering\small
\setlength{\tabcolsep}{4pt}
\begin{tabular}{@{}>{\raggedright\arraybackslash}p{.14\linewidth}
 >{\raggedright\arraybackslash}p{.37\linewidth}
 >{\raggedright\arraybackslash}p{.43\linewidth}@{}}
\toprule
Tape & Component & Writer and reset \\
\midrule
$A$ & Permanent virtual symbols, head marks and epoch guides &
  Epoch routine only, outside recursion. \\
$A$ & Slot payload: strips, staged symbols and stage-record head marks &
  Parent before and after descent; child may overwrite its current slot.
  Save needed inputs on $B$ before descent. \\
$A$ & Slot guides, prefixes and emitted/stop flags &
  Call initializes its own span. Parent resets an entire returned slot
  and writes its own flags before using them. \\
$A,B$ & Ruler construction tracks and short arithmetic workspace
  at frame entrances &
  Active call on its scratch tracks; delimit each run when it is
  constructed. Header and data tracks are not altered. \\
$B$ & Unary header and endpoints &
  Caller or epoch setup before entry; read-only during the call. \\
$B$ & Stationary records: symbols and actual head marks &
  Active call on direct returns and writeback. The owner installs
  the next child's entry records before descent. \\
$B$ & Stationary transfer guides and writeback flags &
  Active call clears the respective bounded component before
  placing new guides. \\
$B$ & Local windows and their head marks, staging fields, saved strips &
  Parent only. Windows are installed in preparation; the slot's
  incoming strip is saved before each descent. \\
$B$ & Local alignment/test guides, short ruler, signs and counters &
  Parent only. Initialize the short ruler, signs and counters before use;
  clear local alignment and test guides before each window transfer. \\
$B$ & Return instruction at $B_c-1$ &
  Parent writes before descent; callee neither writes it nor uses it
  as a terminator. Caller reads it after return. \\
\bottomrule
\end{tabular}
\caption{Track ownership. The reusable child frame on $B$ has the
same layout and rules at the next level.}
\label{tab:track-owners}
\end{table}

\begin{enumerate}
\item[\textup{(I1)}] \emph{Entry.}
The heads are at the left end of the call's $KL$ scratch cells
and at its initialized $B$ header. The $B$ records bear the entry
symbols and head marks prescribed by the caller.
\item[\textup{(I2)}] \emph{Guides.}
Each scan starts at a known position and stops at a current guide
or after a measured walk. The control never uses stale navigation
bits to locate an endpoint; it first delimits or resets the reused
field from trusted bounds.
\item[\textup{(I3)}] \emph{Preservation.}
On descent the parent saves everything it will need from the active
slot in its protected fields. No child alters any other slot, the
persistent components of $A$, or the parent's $B$ fields, including
the instruction at $B_c-1$.
\item[\textup{(I4)}] \emph{Return.}
A call returns both heads to the positions in (I1), with the updated
records in the original coordinates. Only call-owned writable fields
can have changed. Descendant scratch need not retain its old guides.
The caller reads the saved instruction after this return.
\end{enumerate}

These four conditions specify what a recursive call may rely on
at entry, which guides it may trust, which fields it may change,
and what it must return. Navigation guides and flags are distinct
from the marks recording the virtual head positions.
In particular, staging a record through
a slot means using that interval of tape $A$ as temporary storage
while the head on $B$ moves between the source and the destination.
The caller saves any information it still needs from the slot
before descent and resets the slot's guides on return.
For each operation below we give the preconditions, head movements,
postconditions and their cost.

\paragraph{Copy, staged copy and measured walk.}
\emph{Pre.} Each tape has a trusted span containing its head,
the fields to be used and, if needed, a reserved staging field.
A measured walk, including its landing position, stays in the
trusted span. Each span has length at most $h$; its identified
endpoints give (I2). \emph{Steps.} To copy across tapes, move the two heads
in the required virtual order, writing only the designated components.
A rewind follows the trusted opposite endpoint. For a same-tape copy,
stage the source on the opposite tape, hold that head while moving the
first to the destination, then transfer back. For a measured walk, a
ruler of $d$ marked cells directs one move per cell of the other tape.
When initializing $d$ owned cells, write all $d$ cells and suppress
the final move. Rewind the ruler between repeated passes while
the other head waits. \emph{Post.} A copy leaves the heads at the
final cells of the respective passes. A measured walk leaves the
ruler head at its last cell and the other head at the prescribed
offset (at the last owned cell for initialization). Only the named
components are changed, as required by (I3). \emph{Cost.} A fixed
number of passes and repositions in these spans takes $O(h)$ steps.

\subsection{Constructing and resetting a frame}\label{app:frames}

\paragraph{Double a ruler.}
\emph{Pre.} The two heads are at the ruler anchors of the current frame.
Tape $X$ has a trusted $h$-cell run; tape $Y$ has room for a run of
$2h$ cells on its designated scratch component. From (I1) the
anchors are known, and no old $Y$ guide is needed.
\emph{Steps.} Stream the $h$ cells to $Y$, setting a left bit on
its first cell. Advance $Y$ from $h-1$ to $h$ and hold it there
while rewinding $X$. Stream the $h$ cells again, setting a right
bit on cell $2h-1$. Clear every other endpoint bit in the new span
as it is written. Stop at the last cell of each run and rewind
to the anchors together, holding the head on $X$ once it arrives.
\emph{Post.} Both heads are back at their anchors.
The two endpoint bits delimit exactly the $2h$-cell run on $Y$,
and no cells beyond that run were needed. The source and protected
tracks are unchanged, preserving (I2) and (I3).
\emph{Cost.} Each transfer takes at most $h+O(1)$ steps, the
intermediate rewind at most $h+O(1)$, and the simultaneous final
rewind at most $2h+O(1)$. The total is at most $5h+O(1)$.

\paragraph{Initialize a frame.}
\emph{Pre.} Condition (I1) holds. The unary exponent $s$ has
endpoints installed by the parent or epoch routine.
\emph{Steps.} For the unit frame use the fixed layout. Otherwise
halve a unary copy of $s$ repeatedly to obtain $\lfloor\log s\rfloor$,
then divide by five for \eqref{eq:scale}. Use counters of length
$O(s+1)$ for $s-u$ and the child index. Start the ruler at one
cell with both endpoint bits set. Alternate the
doubling direction for $s$ doublings to make the $L$-ruler and
use $s-u$ doublings for the $m$-ruler. The anchors are next
to the counter workspace and protected exponent on scratch
components; on $B$ the longest run fits in the header and
stationary-record region. Use the rulers to delimit the $B$
fields and the $b$ slots on $A$. A slot takes $K$ passes with
the $m$-ruler. On its last pass stop at slot index $Km-1$; step
right to the next slot only if more slots remain. Initialize
the navigation components throughout the bounded fields.
Return both heads to $A_1,B_p$ along the initialized guides.
\emph{Post.} The heads are at $A_1,B_p$, the slots have disjoint
endpoints, and a protected
$m$-ruler is available next to $B_c$. Conditions (I2) and (I3)
hold. \emph{Cost.} The doubling lengths form a geometric series.
Counter operations at the anchors take a fixed polynomial in $s$
in total for ruler construction, hence $O(m)$ by
\eqref{eq:scale}. Each slot and its counter update cost $O(m)$.
All other initialization and repositioning take $O(L)$.

\paragraph{Reset a returned slot.}
\emph{Pre.} The child has returned as in (I4). Dispatch as in
Appendix~\ref{app:writeback}; the heads are then at $A_j,B_c$.
\emph{Steps.} From the known left end $A_j$, use the protected
$m$-ruler in the local $B$ area to overwrite the navigation
component of all $Km$ slot cells, including endpoints. Return
to the guides for the next transfer by scans inside that slot
and the local area. \emph{Post.} The resulting slot guides satisfy
(I2), regardless of what the child wrote. The saved fields and
neighboring slots still satisfy (I3). The same $B_c$ can be
used for the next child. \emph{Cost.} $O(m)$, including the
repositions within the slot and local area.

\subsection{Direct transfers and local transfers}\label{app:transfers}

\paragraph{Serve a direct child.}
\emph{Pre.} The parent has its current records on stationary $B$;
slot $j$ is identified by (I2). \emph{Steps.} Sweep the stationary
navigation component to clear the two alignment flags, then mark
the entering head position and the left end of its radius-$2m$
interval, keeping both flags separate from the actual head mark.
Stage this interval through slot $j$ into the child records on $B$,
in increasing coordinate order. The $A$ head waits while $B$
changes regions. Install the unary child header and the
parent-side instruction and enter at $A_j,B_c$. After the child
returns, dispatch, reset the slot as above, and stage the returned
records through it to the marked parent positions, including their
new head marks. Restore the guide at $A_1$ if child 1 used it.
\emph{Post.} The stationary records are current; the entry and
returned marks of child 1 are available for measuring displacement.
The heads return to the guides for the next transfer in the
parent spans. The child satisfies (I4); the parent retains
(I2) and (I3). \emph{Cost.} A fixed number of
traversals of length $O_{k,\Gamma}(L)$, excluding recursion.

\paragraph{Prepare the windows and strips.}
\emph{Pre.} Child 1 has returned and its updates are in the
stationary records. \emph{Steps.} For each logical tape, order
the entry and returned marks, walk between them, and record the
distance $a_i$ as a unary prefix of an $m$-cell template. Stage the
template through slot 1 into local $B$, keeping its sign there.
Copy it into the successive slots on separate components, rewinding
the template once per slot. For each $i$, start the head on $B$
at the first symbol in \eqref{eq:fresh}, if there is one. Sweep
slots $2,\ldots,b-1$ on $A$, advancing the $B$ head in direction
$\sigma_i$ only as a marked destination receives a symbol. These
incoming lists are consecutive in that direction. An empty list
does not advance $B$. Independently sweep the entire reused
stationary writeback component to clear its flags, even for empty
strips. For each $i$ mark the trailing edge $q_i-\sigma_i3m$
and stage the first window through slot 1 into the local area.
\emph{Post.} The incoming strips have freshly marked prefixes;
the first windows and writeback marks are ready. The heads are
at $A_2$ and a local guide on $B$ for the first window child.
The stationary data and head marks have not changed. This
establishes (I2) and protects the information used in (I3).
\emph{Cost.} A fixed number of $O(L)$ sweeps per logical tape
plus $O(bm)$ for distributing the templates.

\paragraph{Serve and shift a window child.}
\emph{Pre.} The $A$ head is at slot $j$ and the other at a
local $B$ guide. The prepared windows contain the child records.
\emph{Steps.} First save the slot's incoming strips in local
$B$. Clear local alignment and comparison flags within the
bounded windows, preserving their data and actual marks.
Stage each current radius-$2m$ interval through the slot into
the child frame. Install its header and instruction, and enter
at $A_j,B_c$. On return, dispatch and reset the whole slot
before staging the updated records back at their local alignment
guides.

For a child other than the last, mark the proposed next center
$a_i$ cells away in direction $\sigma_i$ and use the $m$-ruler
to mark the endpoints for \eqref{eq:test}. They lie within $2m$
of the old center. Compare all marks before changing any window.
On a pass, copy the outgoing symbols to the slot and mark the
prefix; on a separate component put the retained interval
followed by the saved strip. Read this record and its head mark
back into the window. If $\sigma_i=-1$, use decreasing virtual
order at both transfers. Mark the slot emitted even if all its
prefixes are empty and move to $A_{j+1}$. For a failed test or the
last child, keep $j$ and mark its slot first nonemitted, including
when $j=b$.
\emph{Post.} The heads are at $A_{j+1}$ after a shift, at $A_j$
on stopping, and at a known local $B$ guide in both cases.
Apart from the reusable child frame, only the named local fields
and the active slot were used. The child satisfies (I4), and
the parent preserves (I2) and (I3).
\emph{Cost.} $O(m)$ outside recursion: both $B$ transfer endpoints
are within $O_{k,\Gamma}(m)$ of $B_c$, and the $A$ slot and advance
have span $O_{k,\Gamma}(m)$.

\subsection{Writeback and dispatch}\label{app:writeback}

\paragraph{Write back and finish.}
\emph{Pre.} The first nonemitted slot $j$ has a fresh flag,
its index is in the local $B$ counter, and $A$ is at $A_j$.
The local windows and emitted prefixes give the updated records
of Lemma~\ref{lem:window}. \emph{Steps.} Reset the $A$ head to
$A_1$ by $j-1$ measured leftward slot walks. Each uses $K$ passes
of the short ruler with the countdown kept in the same local
$B$ area. For each logical tape, start at slot 2 on $A$ and the
marked trailing edge of $W_{2,i}$ on stationary $B$. Stream
the emitted prefixes up to the first nonemitted flag; use
$\sigma_i$ on $B$ and advance that head only on a deposit.
Both prefix and stop guides were set after the respective calls.
Use a distinct freshly cleared flag for the next stationary
position. It is the trailing edge of the final window, including
when $a_i=0$ or nothing was emitted. Stage the final window
through slot 1 to that edge. Write empty head marks on the
emitted intervals and the actual exit mark on the remaining
window. The old stationary mark at $q_i$ lies in $W_{2,i}$ and
is overwritten. On a failed test, serve the outstanding
children directly from the restored records. Finish by measured
walks on $A$ and bounded scans of the initialized $B$ region.
\emph{Post.} The records contain exactly one current head mark
per logical tape; the heads are at $A_1,B_p$, giving (I4).
\emph{Cost.} The countdown walks cost $O(m)$ per slot. Writeback
and the final return cost $O(L)$ altogether for fixed $k,\Gamma$.
Each direct suffix transfer costs another $O(L)$.

\paragraph{Dispatch on return.}
\emph{Pre.} A child has returned at $A_j,B_c$ by (I4).
\emph{Steps.} The caller holds $A$ fixed, steps $B$ left to read
$B_c-1$ without writing it, and steps right to $B_c$. At the
outer boundary the saved instruction is to finish.
\emph{Post.} Both heads are back at the child's entrances and
the instruction is in finite control. This protocol respects
(I3) and uses no call stack in the control.
\emph{Cost.} $O(1)$, charged to the caller.

A scan mode repeats a fixed transition pattern until its trusted
endpoint or bounded counter test. Nonconstant counts are recorded
on the tapes. The spans listed above include every repositioning;
the parent never traverses the child's further workspace.

\section{Replies that precede their input}\label{app:early}

\begin{lemma}[One-way input that trails the replies]\label{lem:trailing-input}
For a one-way read-only input head with unit moves, suppose
input $\iota+1$ is not consulted until strictly after reply $\iota$.
The head may lag behind the replies. Then the probability of
the joint event in Lemma~\ref{lem:fast-child} and of the child
not containing the first query consultation is $o(1)$, uniformly
over parents and levels. Theorem~\ref{thm:stores} holds for
these transducers with its same correctness and expected-time
conventions.
\end{lemma}
\begin{proof}
As in Section~\ref{sec:lower}, count a work-tape visit at its
scanned, pre-move position and put transitions after a reply into
the next output interval. The coin row switches at that same
boundary. Thus the parent-entry configuration still depends only
on data and labels outside the parent's subtree, once the coin
table is fixed.

The ordinary decoder of Lemma~\ref{lem:fast-child} needs the
commands that are read, in addition to the schedule that
selects the output offsets. There are three cases.
\begin{itemize}
\item If the first query input has already been consulted when the
  child starts, give the current input index and latched symbol,
  along with the pop counts for the leaves meeting the input
  interval consulted during the child. A run of at most $Dm$
  steps consults a range of at most $Dm+1$ consecutive positions.
  After the query interval all remaining inputs are tests.
  The input and output schedules together cost
  $O_M((S+1)(2+(D+1)m/n_0))=o(m)$ bits. The tape patch and
  simulation are unchanged.
\item If the child finishes before any query input is consulted,
  its selected replies are determined by the loaded data and the
  fixed coin table alone. Include their tuples as one extra
  possible description $\mathcal W$, and include the child's
  own leaf counts as advice for selecting their offsets.
  This costs at most $\kappa\nu$ bits plus a mode bit in the
  description; the bound $c_1 Dm$ still holds. The selected
  output ordinals are fixed, regardless of the finer labels.
\item Otherwise the child contains the transition that makes the
  first query consultation. At each depth there is at most one
  such child, of length at most $N/b$.
\end{itemize}
The decoder distinguishes the two description formats by a mode
bit. In the second case the selected replies supply its guesses;
in the first case the advice is sufficient to reproduce the replies
using the same coin rows and patched work-tape intervals as in the
staged argument. Neither case supplies other information about the
data strings to the decoder.

Including the extra description, the right side of
\eqref{eq:rare} uses $(2b+3)^p+1$ in place of $(2b+3)^p$.
The resulting exception probability $\epsilon_N'$ is still $o(1)$.
The counting of visits in \eqref{eq:once} uses only output
intervals and is unchanged. The total length of children containing
the first query consultation is at most $NH/b$, so the proof of
Theorem~\ref{thm:stores} uses $NH(\epsilon_N'+1/b)$ in place of
$NH\epsilon_N$. This is $o(NH)$, and the same lower bound follows.
\end{proof}


\begin{thebibliography}{99}

\bibitem{Aanderaa}
S.~O. Aanderaa, On $k$-tape versus $(k-1)$-tape real time computation,
in \emph{Complexity of Computation} (R.~M. Karp, ed.), SIAM--AMS
Proceedings \textbf{7}, American Mathematical Society, Providence,
1974, 75--96.

\bibitem{AB}
S.~Arora and B.~Barak, \emph{Computational Complexity: A Modern
Approach}, Cambridge University Press, Cambridge, 2009.
\ddoi{10.1017/CBO9780511804090}.

\bibitem{BGW}
R.~V. Book, S.~A. Greibach and B.~Wegbreit, Time- and tape-bounded
Turing acceptors and AFLs, \emph{J.~Comput. System Sci.} \textbf{4}
(1970), no.~6, 606--621. \ddoi{10.1016/S0022-0000(70)80031-9}.

\bibitem{Furer}
M.~F\"urer, The tight deterministic time hierarchy, in
\emph{Proc.\ 14th Annual ACM Symposium on Theory of Computing},
ACM, 1982, 8--16. \ddoi{10.1145/800070.802172}.

\bibitem{HartmanisStearns}
J.~Hartmanis and R.~E. Stearns, On the computational complexity of
algorithms, \emph{Trans.\ Amer.\ Math.\ Soc.} \textbf{117} (1965),
285--306. \ddoi{10.1090/S0002-9947-1965-0170805-7}.

\bibitem{Hemmerling}
A.~Hemmerling, On the tape-number problem for deterministic time
classes, 2013. \href{https://arxiv.org/abs/1309.7457}{arXiv:1309.7457}.

\bibitem{HS}
F.~C. Hennie and R.~E. Stearns, Two-tape simulation of multitape
Turing machines, \emph{J.~ACM} \textbf{13} (1966), no.~4, 533--546.
\ddoi{10.1145/321356.321362}.

\bibitem{KS}
I.~Komargodski and E.~Shi, Differentially oblivious Turing machines,
in \emph{12th Innovations in Theoretical Computer Science Conference},
LIPIcs \textbf{185} (2021), 68:1--68:19.
\ddoi{10.4230/LIPIcs.ITCS.2021.68}.

\bibitem{LN}
K.~G. Larsen and J.~B. Nielsen, Yes, there is an oblivious RAM lower
bound!, in \emph{Advances in Cryptology---CRYPTO 2018}, Part II,
LNCS 10992, Springer, 2018, 523--542.
\ddoi{10.1007/978-3-319-96881-0_18}.

\bibitem{PD}
M.~P\u{a}tra\c{s}cu and E.~D. Demaine, Logarithmic lower bounds in the
cell-probe model, \emph{SIAM J.~Comput.} \textbf{35} (2006), no.~4,
932--963. \ddoi{10.1137/S0097539705447256}.

\bibitem{PSSN}
R.~Paturi, J.~I. Seiferas, J.~Simon, and R.~E. Newman-Wolfe,
Milking the Aanderaa argument, \emph{Inform.\ and Comput.}
\textbf{88} (1990), no.~1, 88--104.
\ddoi{10.1016/0890-5401(90)90005-3}.

\bibitem{PS}
R.~Paturi and J.~Simon, Lower bounds on the time of probabilistic
on-line simulations, in \emph{Proc.\ 24th Annual Symposium on
Foundations of Computer Science}, IEEE, 1983, 343--350.
\href{https://cseweb.ucsd.edu/~paturi/myPapers/pubs/PaturiSimon_1983_focs.pdf}{Author's copy}.

\bibitem{Paul}
W.~J. Paul, On-line simulation of $k+1$ tapes by $k$ tapes
requires nonlinear time, \emph{Inform.\ and Control} \textbf{53}
(1982), nos.~1--2, 1--8. \ddoi{10.1016/S0019-9958(82)91055-5}.

\bibitem{PSS}
W.~J. Paul, J.~I. Seiferas and J.~Simon, An information-theoretic
approach to time bounds for on-line computation, \emph{J.~Comput.
System Sci.} \textbf{23} (1981), no.~2, 108--126.
\ddoi{10.1016/0022-0000(81)90009-X}.

\bibitem{PF}
N.~Pippenger and M.~J. Fischer, Relations among complexity measures,
\emph{J.~ACM} \textbf{26} (1979), no.~2, 361--381.
\ddoi{10.1145/322123.322138}.

\bibitem{SW}
A.~Z. Salamon and M.~Wehar, A different proof of the time hierarchy
theorem, \emph{13th Workshop on Fixed Points in Computer Science},
2026. \href{https://fics2026.github.io/Salamon-Wehar.pdf}{Workshop manuscript}.


\bibitem{Lean4}
L.~de Moura and S.~Ullrich, The Lean 4 theorem prover and programming
language, in \emph{Automated Deduction---CADE 28}, LNCS 12699,
Springer, 2021, 625--635.
\ddoi{10.1007/978-3-030-79876-5_37}.

\bibitem{TwoTapesLean}
O.~Okechukwu, Lean formalization of online two-tape simulation
of multitape Turing machines, 2026.
\href{https://github.com/obinnaokechukwu/math-results/tree/f4d62932ad0554643639cc9b7d7302302bb2c7e1/results/two-tapes}{GitHub, source snapshot f4d62932ad05}.
\end{thebibliography}
\end{document}